\documentclass[11pt]{article}
\usepackage{fullpage}
\usepackage[utf8]{inputenc}
\usepackage[T1]{fontenc}
\usepackage{lmodern}
\usepackage{amssymb}
\usepackage{mathtools}
\usepackage{amsthm}
\usepackage{booktabs}
\usepackage{enumitem}
\usepackage{needspace}
\usepackage{microtype}
\usepackage{tikz}
\PassOptionsToPackage{hyphens}{url}
\usepackage[colorlinks, allcolors=blue]{hyperref}
\usepackage[capitalize, nameinlink, noabbrev]{cleveref}

\newlist{proofcases}{enumerate}{1}
\setlist[proofcases]{label=\textbf{Case~\arabic*.},ref=\arabic*,
	wide=0pt,leftmargin=0pt,itemsep=.7\baselineskip,topsep=.55\baselineskip,
	listparindent=\parindent,parsep=0pt}
\newcommand{\caseof}[1]{Case~\ref{#1}}
\newcommand{\henceforth}[1]{\par\smallskip\noindent\emph{#1}\par}

\usetikzlibrary{arrows.meta}
\tikzset{
	every picture/.style={>=latex},
	foo/.tip={latex},
	bar/.tip={Circle[length=4pt,open]},
	input/.style={circle, draw=none, inner sep=.2mm},
	gate/.style={circle, draw, minimum size=4mm, inner sep=.2mm},
	wire/.style={->},
	negwire/.style={wire, -{foo[black] . bar}}
}

\DeclareMathOperator{\MOD}{MOD}
\DeclareMathOperator{\AND}{AND}
\DeclareMathOperator{\OR}{OR}
\DeclareMathOperator{\PAR}{PAR}
\DeclareMathOperator{\MAJ}{MAJ}
\newcommand{\MODnr}{\MOD_{n}^{3,r}}
\newcommand{\F}{\mathbb{F}}
\newcommand{\cc}[1]{\ensuremath{\mathsf{#1}}}
\renewcommand{\P}{\cc{P}}
\newcommand{\E}{\cc{E}}
\newcommand{\NP}{\cc{NP}}
\newcommand{\AC}{\cc{AC}}
\newcommand{\ind}[1]{[#1]}

\newtheorem{theorem}{Theorem}
\newtheorem{corollary}{Corollary}
\newtheorem{lemma}{Lemma}
\newtheorem{conjecture}{Conjecture}

\begin{document}
\title{The Exact Circuit Complexity of Counting Modulo 3}
\author{
	Nikolai Chukhin
	\thanks{JetBrains Research. Email: \url{buyolitsez1951@gmail.com}}
	\and
	Alexander Golovnev
	\thanks{Cornell University. Email: \url{alexgolovnev@gmail.com}}
	\and
	Arist Kojevnikov
	\thanks{Independent researcher. Email: \url{arist.kojevnikov@gmail.com}}
	\and
	Alexander~S. Kulikov
	\thanks{JetBrains Research. Email: \url{alexander.s.kulikov@gmail.com}}
}
\date{}
\maketitle

\begin{abstract}
	In~1977, Stockmeyer proved a lower bound of $2.5n-O(1)$ binary gates for a broad class of symmetric Boolean functions. His bound applies in particular to majority and to counting modulo~$3$ and~$4$. It is tight up to an additive constant for counting modulo~$4$. For nearly fifty years, no stronger lower bound was known for any symmetric Boolean function.

	We determine the exact circuit complexity of the function
	\[
		\MODnr(x_1,\dotsc,x_n)=\ind{x_1+\dotsb+x_n\equiv r\pmod 3}.
	\]
	In~2015, Knuth conjectured that it equals
	\[
		3n-5-\ind{n+r \equiv 0 \pmod 3}
	\]
	for all $n \ge 3$ and $r \in \{0,1,2\}$. In~2022, Kulikov, Pechenev, and Slezkin established the matching upper bound. We give a self-contained proof of the lower bound $3n-11$. A refinement, formally verified in Lean, yields the exact bound and settles Knuth's conjecture.

	Our proof proceeds by induction on the dimension of an affine subspace of~$\F_2^n$. At each step, we impose affine equations and count the gates and inputs we eliminate. The number we need to eliminate depends on how many dimensions we lose and how many terms disappear from the sum $x_1+\dotsb+x_n$ after we impose these equations.
\end{abstract}

\section{Circuit Complexity of Symmetric Functions}

An \emph{unrestricted Boolean circuit} is a fan-in-two circuit whose gates compute arbitrary binary Boolean operations, with no bounds on fan-out or depth.
Write $G(C)$ for the number of gates in a circuit~$C$, excluding input nodes. The \emph{circuit complexity} of a Boolean function~$f$ is
\[
	G(f) = \min\{G(C) \mid C \text{ computes } f\}.
\]

Almost all Boolean functions on~$n$ variables have circuit complexity $\Theta(2^n/n)$~\cite{Shannon49,Lup59}. For decades, however, no superlinear lower bound was known for any explicit function in $\P$, $\NP$, or even $\E^\NP$.
Recently announced bounds include $n\log^{\Omega(1)} n$ for explicit functions in~$\P$~\cite{Ope26e,Cla26b} (see also~\cite{Wil26}) and $\Omega(n\sqrt{\log n})$ for a language in~$\E^\NP$ on infinitely many input lengths~\cite{Wil13,JMV15,Ope26c,Cla26a}.
Still, no lower bound of $\Omega(n\log n)$ is known for any explicit function in these classes.

Until recently, the best lower bounds were linear, and their proofs relied on \emph{gate elimination}.
Successive refinements raised the lower bound from $3n-o(n)$~\cite{Blu84} to \mbox{$(3+1/86)n-o(n)$}~\cite{FGHK16}, then to $3.1n-o(n)$~\cite{DBLP:conf/stoc/Li022} and $4n-O(\log n)$~\cite{MS26}.
A different argument, based on the cutwidth of cubic graphs, gives a bound of $(4.5624-\varepsilon)n$~\cite{MSW26}.
Gate elimination itself has a limit: for its standard formalizations, there is an explicit constant~$c$ for which the method cannot prove a lower bound of~$cn$~\cite{DBLP:journals/jcss/GolovnevHKK18}.\footnote{The value of~$c$ depends on the formalization of gate elimination.}

Can a refinement of gate elimination give a tight lower bound for a natural function of linear circuit complexity? We investigate this question for the modular counting function $\MODnr \colon \{0,1\}^n \to \{0,1\}$ defined by\footnote{We use Iverson brackets. For a predicate~$P$, $\ind{P}=1$ if $P$ holds and $\ind{P}=0$ otherwise.}
\[
	\MODnr(x_1, \dotsc, x_n)=\ind{x_1+\dotsb+x_n \equiv r \pmod 3}.
\]

\subsection{Symmetric Functions}

A Boolean function is \emph{symmetric} if its value depends only on the Hamming weight of its input. Three canonical examples are parity ($\PAR$), majority ($\MAJ$), and counting modulo~3 ($\MODnr$). For these functions, lower bounds in restricted models include Khrapchenko's $\Omega(n^2)$ lower bound on de~Morgan formulas computing $\MAJ$~\cite{Khr71}, H{\aa}stad's $2^{\Omega(n^{1/(d-1)})}$ lower bound on depth-$d$ $\AC$-circuits computing $\PAR$~\cite{DBLP:conf/stoc/Hastad86}, and the $2^{\Omega(n^{1/(2d)})}$ lower bound of Razborov and Smolensky on depth-$d$ $\AC[2]$-circuits computing $\MODnr$~\cite{R87,DBLP:conf/stoc/Smolensky87}.

In the unrestricted model, every symmetric Boolean function has a linear-size circuit: Demenkov, Kojevnikov, Kulikov, and Yaroslavtsev~\cite{DBLP:journals/ipl/DemenkovKKY10} showed how to compute the Hamming weight in binary with $4.5n+o(n)$ gates, so every symmetric function has circuit complexity at most $4.5n+o(n)$.
For the three functions above, we have
\[
	G(\PAR)=n-1, \qquad G(\MAJ) \le 4.5n+o(n), \qquad G(\MODnr) \le 3n.
\]

In~1977, Stockmeyer~\cite{DBLP:journals/mst/Stockmeyer77} proved a lower bound of $2.5n-O(1)$ for a broad class of symmetric functions, including $\MAJ$, $\MODnr$, and counting modulo~$4$. For counting modulo~$4$, he also gave circuits of size $2.5n+O(1)$, so the bound is tight up to an additive constant. Until now, this was the strongest lower bound known for any symmetric function in the unrestricted model.

\subsection{Counting Modulo 3}

For very few symmetric functions do we know the circuit complexity precisely.
The easiest cases are $\AND$, $\OR$, and $\PAR$: each of them requires exactly $n-1$ gates.
The next natural example is the threshold function $\operatorname{THR}^2$, which outputs~$1$ if and only if at least two input bits equal~$1$: it can be computed with $2n+o(n)$ gates~\cite{Dunne84}, and gate elimination gives a matching lower bound of $2n-O(1)$~\cite{Sch74}.
Counting modulo~$3$ turned out to be harder: despite several applications of gate elimination~\cite{DBLP:journals/mst/Stockmeyer77,kojevnikov2010circuit}, a gap between $2.5n$ and $3n$ remained.

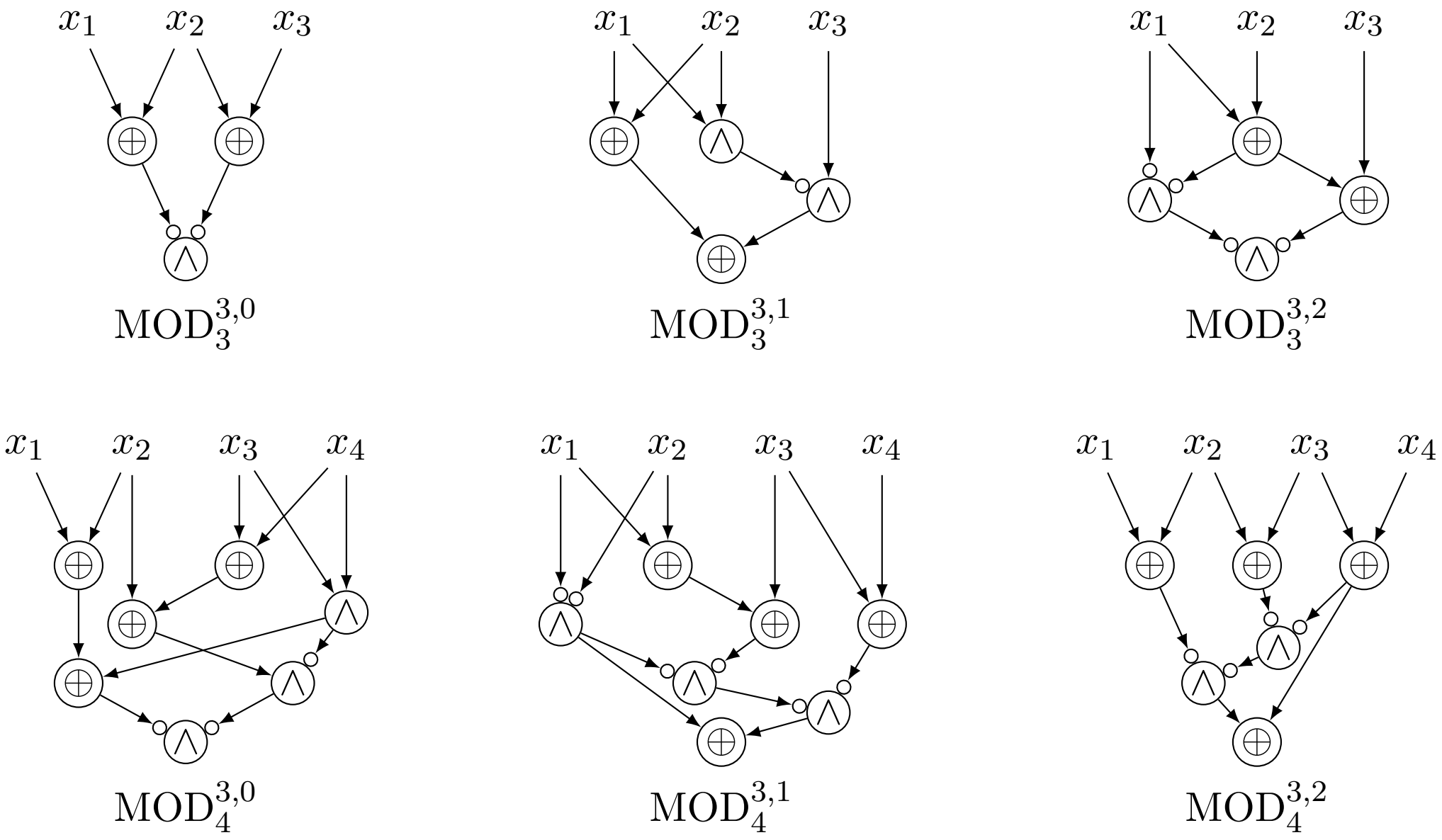
\begin{figure}[!ht]
	\begin{center}
		\begin{tikzpicture}[yscale=1.1]
			\begin{scope}
				\foreach \i in {1, 2, 3}
					\node[input] (x\i) at (\i, 2) {$x_{\i}$};
				\foreach \n/\x/\y/\l in {g1/1.5/1/\oplus, g2/2.5/1/\oplus, g3/2/0/\land}
					\node[gate] (\n) at (\x,\y) {$\l$};
				\foreach \f/\t in {x1/g1, x2/g1, x2/g2, x3/g2}
					\draw[wire] (\f) -- (\t);
				\foreach \f/\t in {g1/g3, g2/g3}
					\draw[negwire] (\f) -- (\t);
				\node at (2, -.55) {$\MOD_3^{3,0}$};
			\end{scope}

			\begin{scope}[xshift=5cm]
				\foreach \i in {1, 2, 3}
					\node[input] (x\i) at (\i, 2) {$x_{\i}$};
				\foreach \n/\x/\y/\l in {g3/1/1/\oplus, g4/2/1/\land, g5/3/.5/\land, g6/2/0/\oplus}
					\node[gate] (\n) at (\x,\y) {$\l$};
				\foreach \f/\t in {x1/g3, x2/g3, x1/g4, x2/g4, x3/g5, g3/g6, g5/g6}
					\draw[wire] (\f) -- (\t);
				\foreach \f/\t in {g4/g5}
					\draw[negwire] (\f) -- (\t);
				\node at (2, -.55) {$\MOD_3^{3,1}$};
			\end{scope}

			\begin{scope}[xshift=10cm]
				\foreach \i in {1, 2, 3}
					\node[input] (x\i) at (\i, 2) {$x_{\i}$};
				\foreach \n/\x/\y/\l in {g3/2/1/\oplus, g4/3/0.5/\oplus, g5/1/0.5/\land, g6/2/0/\land}
					\node[gate] (\n) at (\x,\y) {$\l$};
				\foreach \f/\t in {x1/g3, x2/g3, x3/g4, g3/g4}
					\draw[wire] (\f) -- (\t);
				\foreach \f/\t in {x1/g5, g3/g5, g5/g6, g4/g6}
					\draw[negwire] (\f) -- (\t);
				\node at (2, -.55) {$\MOD_3^{3,2}$};
			\end{scope}

			\begin{scope}[yshift=-3.6cm, xshift=-.5cm]
				\foreach \i in {1, 2, 3, 4}
					\node[input] (x\i) at (\i, 2) {$x_{\i}$};
				\foreach \n/\x/\y/\l in {g5/1.5/1/\oplus, g4/4/0.6/\land, g7/3/1/\oplus, g8/2/0.5/\oplus, g6/1.5/0/\oplus, g9/3.5/0/\land, g10/2.5/-.5/\land}
					\node[gate] (\n) at (\x,\y) {$\l$};
				\foreach \f/\t in {x3/g7, x4/g7, x3/g4, x4/g4, x1/g5, x2/g5, x2/g8, g7/g8, g4/g6, g5/g6, g8/g9}
					\draw[wire] (\f) -- (\t);
				\foreach \f/\t in {g4/g9, g9/g10, g6/g10}
					\draw[negwire] (\f) -- (\t);
				\node at (2.5, -1.05) {$\MOD_4^{3,0}$};
			\end{scope}

			\begin{scope}[yshift=-3.6cm, xshift=4.5cm]
				\foreach \i in {1, 2, 3, 4}
					\node[input] (x\i) at (\i, 2) {$x_{\i}$};
				\foreach \n/\x/\y/\l in {g5/1/.5/\land, g4/2/1/\oplus, g6/3/0.5/\oplus, g7/4/0.5/\oplus, g8/2.25/0/\land, g9/3.5/-0.25/\land, g10/2.5/-0.5/\oplus}
					\node[gate] (\n) at (\x,\y) {$\l$};
				\foreach \f/\t in {x1/g4, x2/g4, g4/g6, x3/g6, x3/g7, x4/g7, g5/g10, g9/g10}
					\draw[wire] (\f) -- (\t);
				\foreach \f/\t in {x1/g5, x2/g5, g5/g8, g6/g8, g7/g9, g8/g9}
					\draw[negwire] (\f) -- (\t);
				\node at (2.5, -1.05) {$\MOD_4^{3,1}$};
			\end{scope}

			\begin{scope}[yshift=-3.6cm, xshift=9.5cm]
				\foreach \i in {1, 2, 3, 4}
					\node[input] (x\i) at (\i, 2) {$x_{\i}$};
				\foreach \n/\x/\y/\l in {g4/1.5/1/\oplus, g5/3.5/1/\oplus, g6/2.5/1/\oplus, g7/2.7/0.3/\land, g8/2/0/\land, g9/2.5/-0.5/\oplus}
					\node[gate] (\n) at (\x,\y) {$\l$};
				\foreach \f/\t in {x1/g4, x2/g4, x3/g5, x4/g5, x2/g6, x3/g6, g8/g9, g5/g9}
					\draw[wire] (\f) -- (\t);
				\foreach \f/\t in {g5/g7, g6/g7, g7/g8, g4/g8}
					\draw[negwire] (\f) -- (\t);
				\node at (2.5, -1.05) {$\MOD_4^{3,2}$};
			\end{scope}
		\end{tikzpicture}
	\end{center}
	\caption{Optimal circuits for $\MODnr$ with $n \in \{3,4\}$ and $r \in \{0,1,2\}$. The gates compute $\AND$ ($\land$) or $\mathrm{XOR}$ ($\oplus$). Open circles on wires denote free negations.}
	\label{fig:circuits}
\end{figure}

In~2015, Knuth~\cite{Knuth:2015:ACP:2898950} used SAT solvers to determine $G(\MODnr)$ for $3 \le n \le 5$ and all $r \in \{0,1,2\}$. He obtained the following values.
\begin{center}
	\begin{tabular}{@{}lccc@{}}
		\toprule
		& $r=0$ & $r=1$ & $r=2$\\
		\midrule
		$n=3$ & $3$ & $4$ & $4$\\
		$n=4$ & $7$ & $7$ & $6$\\
		$n=5$ & $10$ & $9$ & $10$\\
		\bottomrule
	\end{tabular}
\end{center}
\Cref{fig:circuits} shows optimal circuits for $n=3$ and $n=4$. Guided by the values in the table, Knuth formulated the following conjecture.

\begin{conjecture}[Answer to exercise~$480$ in~\cite{Knuth:2015:ACP:2898950}]
	\label{conj:main}
	For all $n \ge 3$ and all $r \in \{0,1,2\}$,
	\[
		G(\MODnr)=3n-5-\ind{n+r \equiv 0 \pmod 3}.
	\]
\end{conjecture}

In~2022, Kulikov, Pechenev, and Slezkin~\cite{DBLP:conf/mfcs/KulikovPS22} constructed circuits of the conjectured size for all $n \ge 3$ and all $r \in \{0,1,2\}$.

\subsection{Our Contribution}

We resolve \Cref{conj:main} by proving the matching lower bound
\[
	G(\MODnr) \ge 3n-5-\ind{n+r \equiv 0 \pmod 3}
\]
for all $n \ge 3$ and all $r \in \{0,1,2\}$. \Cref{sec:lower} gives a self-contained proof of the lower bound $3n-11$. Its final subsection (\Cref{sec:lean}) outlines how to close the remaining gap and links to the full proof in Lean~4.

Our proof uses the affine-substitution method of Demenkov and Kulikov~\cite{DK11}, further developed by Golovnev and Kulikov~\cite{GK16} and by Find, Golovnev, Hirsch, and Kulikov~\cite{FGHK16}. Each substitution imposes one affine equation over~$\F_2$ and simplifies the circuit.
As long as the restricted function is nonconstant, we can make another substitution, so the lower bound depends on how many gates each step eliminates and on how many steps we can make.
For symmetric functions, however, the process can stop early.

For even~$n$, the equations $x_{2i-1} \oplus x_{2i} = 1$ for $i = 1, \dots, n/2$ define an affine subspace of dimension~$n/2$ on which every input has Hamming weight~$n/2$. Every symmetric function is constant there. Thus if we rely on dimension alone to ensure nonconstancy, we can count on at most $n/2$ steps.
In the argument of Demenkov and Kulikov~\cite{DK11}, each substitution is guaranteed to eliminate three gates.
With only $n/2$ steps, this gives a lower bound of at most $3n/2$.

In this example, the function becomes constant early because each equation removes two terms from the sum $x_1+\dotsb+x_n$ that we count modulo~$3$: on the subspace, $x_{2i-1}+x_{2i}$ is always equal to~$1$.
We therefore also track the number of terms, and the more terms a step removes, the fewer nodes (gates and inputs that the circuit still uses) it needs to eliminate.
A step that removes no terms must eliminate six nodes, and a step that removes one term must eliminate four.
The main difficulty is that one equation can force further relations among the remaining coordinates, so that more terms merge or cancel.
For example, if $x_1 \oplus x_2 = x_3 \oplus x_4$ already holds, then imposing $x_1=x_2$ also forces $x_3=x_4$, so the four terms $x_1+x_2+x_3+x_4$ merge into two, $2x_1+2x_3$.

\subsection{AI Disclosure}

The authors conceived the idea of using affine substitutions to study the circuit complexity of $\MODnr$ roughly five years ago. They showed that $\MODnr$ is an affine disperser of dimension $n/2+O(1)$. In other words, for some absolute constant~$c$, the function is nonconstant on every affine subspace of~$\F_2^n$ of dimension at least $n/2+c$. By assigning different weights to $\mathrm{XOR}$ gates, $\AND$ gates, and inputs, they obtained a lower bound of $23n/9-O(1)$. ChatGPT Astra~6.3 subsequently strengthened this argument for subspaces on which no coordinate is constant and no two coordinates agree up to negation. It proved that, for some absolute constant~$c'$, $\MODnr$ is nonconstant on every such subspace of dimension at least $n/3+c'$. This strengthening enabled us to raise the circuit lower bound to $3n-O(1)$.

ChatGPT Astra~6.3, Claude Opus~5.6, and Gemini Neon assisted with editing the manuscript and identifying inconsistencies in earlier drafts.

\section{Boolean Circuits}

A \emph{Boolean circuit}~$C$ is a directed acyclic graph with input nodes $x_1, \dots, x_n$, gates computing arbitrary binary Boolean operations, and a single designated output wire.
Constants and wire inversions (including an inversion on the output wire) are free.
The \emph{outdegree} of a node is the number of wires leaving it, including the output wire.
If two \emph{parallel} wires lead from a node to the same gate, we count both.
We call a node \emph{used} if its outdegree is positive.

We call a gate of outdegree exactly~$k$ a \emph{$k$-gate} and a gate of outdegree at least~$k$ a \emph{$k^+$-gate}. We use the same convention for inputs and for nodes of either kind. For example, a $1$-node is either a $1$-input or a $1$-gate. If a wire goes from~$A$ to~$B$, we call~$A$ a \emph{predecessor} of~$B$ and~$B$ a \emph{successor} of~$A$.

Write $I(C)$ for the number of distinct inputs used by~$C$. Throughout our proof, we track the combined complexity measure
\[
	\mu(C) = G(C) + I(C).
\]
Up to free inversions on incoming and outgoing wires, the only binary Boolean operations depending essentially on both arguments are exclusive-or ($\mathrm{XOR}$, denoted by~$\oplus$) and conjunction ($\AND$, denoted by~$\land$).
The \emph{factors} of an $\AND$ gate are the Boolean functions carried on its two incoming wires, incorporating any wire inversions.
We also use this term for the two predecessors of the gate.
Setting either factor to~$0$ \emph{blocks} the $\AND$ gate, forcing its output to be constant.

\section{New Lower Bound}\label{sec:lower}

We use~$\F_2$ for affine subspaces and parities and~$\F_3$ for the modular sum. We view a bit in $\{0,1\}$ as an element of either field according to context.

To apply induction after a substitution, we allow the coordinates to satisfy affine relations and the terms in the modular sum to have either sign. An \emph{admissible instance} is a quadruple $(n,S,f,C)$ satisfying the following conditions.
\begin{enumerate}
	\item $n \ge 0$ is the \emph{current} number of coordinates, and $S \subseteq \F_2^n$ is a nonempty affine subspace of dimension $d = \dim S$.
	\item Each coordinate $x_i$ is nonconstant on~$S$, as is each parity $x_i \oplus x_j$ with $i \ne j$.
		In other words, every nontrivial affine relation that holds on~$S$ involves at least three coordinates.
		Equivalently, writing $S = s + V$, the linear forms $v \mapsto v_i$ on~$V$ are nonzero and pairwise distinct.
	\item The target function on~$S$ has the form
	\begin{equation}\label{eq:test}
		f(x) = \ind{\textstyle\sum_{i=1}^{n} \alpha_i x_i = r},
		\qquad r \in \F_3, \qquad
		\alpha_i \in \F_3^\times = \{1,-1\}.
	\end{equation}
	Thus \emph{every coefficient is nonzero}. We absorb any additive constant into~$r$.
	\item The circuit~$C$ takes the $n$ inputs $x_1,\dots,x_n$ and computes~$f$ on~$S$.
		Its behavior outside~$S$ is arbitrary.
		Some inputs may be unused, for example, when the affine relations on~$S$ determine them from the other inputs.
		Unused inputs still count toward~$n$, but not toward~$I(C)$.
\end{enumerate}
We have $d \le n$, and for $n=0$ the space~$S=\F_2^0$ is a single point.
Note that the signs~$\alpha_i$ are only a~convenience: we can make all coefficients equal to~$1$ without changing $d$, $n$, $G(C)$, or $I(C)$. Indeed, if $\alpha_i=-1$, complement coordinate~$i$ in~$S$, replace~$r$ by $r+1$, and invert all wires leaving~$x_i$. The new coefficient is~$1$ because $-x_i=(1-x_i)-1$, and the instance remains admissible.

\begin{theorem}\label{thm:main}
	For every admissible instance,
	\begin{equation}\label{eq:main}
		\mu(C) \ge \Phi(S) - 11,
		\qquad \text{where } \Phi(S) = 6\dim S - 2n.
	\end{equation}
\end{theorem}

\begin{corollary}
	Every circuit computing $\MODnr$ on the full Boolean cube $\F_2^n$ contains at least $3n - 11$ gates.
\end{corollary}
\begin{proof}
	Take $S = \F_2^n$ and $\alpha_1 = \dots = \alpha_n = 1$. Then $\Phi(S) = 6n - 2n = 4n$, and since $I(C) \le n$, \Cref{thm:main} yields $G(C) = \mu(C) - I(C) \ge 4n - 11 - n = 3n - 11$.
\end{proof}

In proving \Cref{thm:main}, we must distinguish between $I(C)$ in the measure~$\mu$ and $n$ in the potential~$\Phi$. A coordinate can remain in the sum~\eqref{eq:test} even after the circuit stops using it. It then contributes to~$n$ but no longer to~$I(C)$.

\subsection{The Affine Case}

An \emph{affine bit} (or \emph{parity}) is a possibly complemented $\mathrm{XOR}$ of a subset of the coordinates. This includes the constants~$0$ and~$1$.
Our proof repeatedly restricts~$S$ by affine equations and eliminates gates, and for this the target must remain sufficiently complex.
What if, after several restrictions, it agrees with an affine bit on~$S$?
Such a~function may have a~very simple circuit, so we cannot hope to eliminate many more gates.
Fortunately, we do not need to: the following lemma shows that this can happen only when the potential~$\Phi(S)$ is already small, and then the lower bound in~\eqref{eq:main} follows easily.

\begin{lemma}\label{lem:affine}
	If the target function~$f$ of an admissible instance is affine on~$S$, then $\Phi(S) \le 10$.
\end{lemma}

To prove \Cref{lem:affine}, we use the following observation: if the sum of the coordinates avoids some residue modulo~$3$ on an~affine subspace, and no two coordinates are equal or complementary there, then the dimension of this subspace is at~most roughly a~third of the number of coordinates.
If~$f$ is constant on~$S$, then the sum $x_1+\dotsb+x_n$ avoids at~least one residue, and the observation applies directly.
If~$f$ is affine but not constant, we can slightly modify the sum so that it also avoids a~residue.

It is convenient to replace bits by signs. For a bit $x \in \F_2$, define its sign $\sigma(x) = 1 - 2x \in \{1,-1\} \subseteq \F_3$. Throughout this subsection, all sums of signs are evaluated in~$\F_3$.
Since $\sigma(x)=1+x$ in~$\F_3$, a~sum of $N$~signs is never zero on a~subspace if and only if the sum of the corresponding bits avoids the residue~$-N$ modulo~$3$.

\begin{lemma}\label{lem:signsum}
	Let $T \subseteq \F_2^N$ be a nonempty affine subspace of dimension~$d$ with $N \ge 1$. Suppose that the coordinates are pairwise distinct up to negation on~$T$ and that
	\[
		W(x) = \sum_{j=1}^{N} \sigma(x_j) \ne 0 \qquad \text{for all } x \in T.
	\]
	Then $N \ge 3d - 5$.
\end{lemma}

\begin{proof}
	Note first that at most one coordinate can be constant on~$T$, since two constant coordinates would agree up to negation. For $i \ne j$, the nonconstant affine bit $x_i \oplus x_j$ takes each value equally often on~$T$. The signs are therefore orthogonal on~$T$, with
	\[
		\sum_{x \in T} \sigma(x_i)\sigma(x_j) = \sum_{x \in T} \sigma(x_i \oplus x_j) = 0.
	\]
	Now $W(x)^2 = 1$ for any $x \in T$ because $W(x) \in \F_3^\times$. Expanding the square and summing over~$T$ gives $N|T| = |T|$ in~$\F_3$. Since $|T| = 2^d \not\equiv 0 \pmod 3$, it follows that $N \equiv 1 \pmod 3$.

	We now show that if $N > 1$, then every coordinate of~$T$ is uniquely determined by the remaining coordinates. Suppose that this fails for a~coordinate~$x_k$.
	Then $T$~contains two points that differ only in~$x_k$.
	Since $T$~is affine, adding their difference to any point of~$T$ gives a~point of~$T$ again, so we can flip~$x_k$ in any point of~$T$ without leaving~$T$.
	The flip does not change the sum $R(x)=\sum_{i \ne k} \sigma(x_i)$, but it changes the sign of~$\sigma(x_k)$. As $W$~is nonzero at both points, neither $R(x)+1$ nor $R(x)-1$ is zero in~$\F_3$, and hence $R(x)=0$ for any $x \in T$.
	Now take any $j \ne k$, multiply $R(x)=0$ by~$\sigma(x_j)$, and sum over all $x \in T$. By orthogonality, only the term with $i=j$ survives, and it contributes~$|T|$. Thus $|T|=0$ in~$\F_3$, a~contradiction.

	Now suppose the lemma fails and choose a counterexample minimizing~$N$. Clearly $N > 1$, since $N = 1$ implies $d \le 1$ and $1 \ge 3d - 5$. Partition~$T$ according to the value of the nonconstant parity $x_1 \oplus x_2$. The two halves are parallel affine spaces of dimension $d - 1$. Two distinct coordinates agree up to negation on a half precisely when their $\mathrm{XOR}$ has the same linear part on~$T$ as $x_1 \oplus x_2$. Indeed, this is the only nonzero linear form that vanishes on the common direction of the halves. Such colliding pairs are disjoint. In particular, if~$T$ already had a constant coordinate, it pairs with any nonconstant coordinate that becomes constant on the halves.

	We \emph{reduce} each half as follows: delete all complementary pairs and replace each equal pair $(x_i, x_j)$ by the single coordinate $1 - x_i$. Because $\sigma(x_i) + \sigma(1-x_i) = 0$ and $2\sigma(x_i) = \sigma(1 - x_i)$ in~$\F_3$, the resulting sign sum agrees pointwise with~$W$ and therefore never vanishes. Consequently, the reduced image of each half is a nonempty affine subspace with at least one coordinate and with coordinates pairwise distinct up to negation.

	Each colliding pair is equal on one half and complementary on the other. Label the two halves $T_1, T_2$ so that their respective numbers of equal pairs satisfy $u \ge v$ (note that $u + v \ge 1$ because $(x_1, x_2)$ is itself a pair, so $u \ge 1$). The reduction described above removes $u + 2v \ge 1$ coordinates from~$T_1$: one for each of the $u$~equal pairs and two for each of the $v$~complementary pairs. Compared with~$T$, the dimension decreases by at most $1 + v$: one for the equation fixing $x_1 \oplus x_2$, plus at most one for each of the $v$ deleted complementary pairs. If $u > v$, then since both $N$ and $N - u - 2v$ are congruent to~$1$ modulo~$3$, we have $u - v \equiv 0 \pmod 3$ and hence $u - v \ge 3$. Thus $u + 2v \ge 3(1 + v)$, so the reduced image of~$T_1$ yields a smaller counterexample, contradicting the minimality of~$N$.

	It remains to consider $u=v\ge 1$. Reducing~$T_1$ removes exactly $3v$ coordinates, so it suffices to show that at most $v$ dimensions are lost. Pick a pair~$P$ that is complementary on~$T_1$. On~$T_2$ it survives as a single coordinate.

	Suppose first that at least two coordinates remain in the reduced image of~$T_2$. By the property proved above, the bit representing~$P$ is determined by the others. If deleting~$P$ first from~$T_1$ lowered its dimension, two distinct points of~$T_1$ would agree outside~$P$. Their difference would flip exactly the two coordinates of~$P$. Since $T_1$ and $T_2$ are parallel, adding this difference to any point of~$T_2$ would give another point of~$T_2$. In the reduced image of~$T_2$, these two points would differ only in the bit representing~$P$, a~contradiction. Thus the total dimension loss on~$T_1$ is at most $1+(v-1)=v$, again yielding a smaller counterexample.

	Finally, if only a single coordinate remains in the reduced image of~$T_2$, then $u = v = 1$ and there are no unpaired coordinates, giving $N = 4$. Since every coordinate is determined by the others on~$T$, we have $d \le 3$, which satisfies $4 \ge 3d - 5$.
\end{proof}

\begin{proof}[Proof of \Cref{lem:affine}]
	If $n = 0$, then $d = 0$ and $\Phi(S) = 0 \le 10$. Assume therefore that $n > 0$ and that all coefficients equal~$1$.

	Suppose first that $f$ is constant on~$S$. Regardless of whether $f \equiv 0$ or $f \equiv 1$, the sum $\sum_{i=1}^n x_i$ avoids at least one residue $a \in \F_3$ on~$S$. Putting $c = 2a - n \in \F_3$, we obtain
	\[
		\sum_{i=1}^{n} \sigma(x_i) + c = 2\Bigl(a - \sum_{i=1}^{n} x_i\Bigr) \ne 0 \qquad \text{for all } x \in S.
	\]
	If $c = 0$, \Cref{lem:signsum} immediately gives $n \ge 3d - 5$, i.e., $\Phi(S) \le 10$. Otherwise $c \in \F_3^\times$; choose a constant bit $e \in \F_2$ with $\sigma(e) = c$ and introduce a fresh free variable $w \in \F_2$ to form the affine subspace
	\[
		T = \{(x_1 \oplus w, \ldots, x_n \oplus w, e \oplus w) \mid x \in S,\ w \in \F_2\} \subseteq \F_2^{n+1}.
	\]
	The last coordinate determines~$w$, after which the first $n$ coordinates determine~$x$, so $\dim T = d + 1$. Pairwise $\mathrm{XOR}$s among the first $n$ coordinates are unchanged, and for each~$i$ the parity $(x_i \oplus w) \oplus (e \oplus w) = x_i \oplus e$ is nonconstant because $x_i$ is nonconstant on~$S$. The sign sum on~$T$ equals $\sigma(w)\bigl(\sum_{i=1}^n \sigma(x_i) + c\bigr) \ne 0$. Applying \Cref{lem:signsum} to~$T$ gives $n + 1 \ge 3(d + 1) - 5$, whence $\Phi(S) \le 6 \le 10$.

	Now suppose that $f$ is affine and nonconstant on~$S$. Introduce a fresh free bit $y \in \F_2$, append the two coordinates $1 - y$ and $y \oplus f(x)$, and test whether the sum of all $n + 2$ coordinates equals $r + 1$ in~$\F_3$. Both appended coordinates are affine and nonconstant. Neither agrees up to negation with any original coordinate because~$y$ is free, and their $\mathrm{XOR}$ is $1 \oplus f(x)$, which is nonconstant on~$S$. The new space has dimension $d+1$ because we can recover both $x$ and $y$. Whenever $f(x) = 0$, the two new bits contribute~$1$ to a sum different from~$r$ modulo~$3$. Whenever $f(x) = 1$, they contribute~$0$ or~$2$ to a sum congruent to~$r$ modulo~$3$. Hence the new test is identically zero. By the constant case proved above,
	\[
		\Phi(S) + 2 = 6(d + 1) - 2(n + 2) \le 10,
	\]
	which completes the proof.
\end{proof}

\subsection{Minimal Counterexample}\label{sec:rules}

We prove \Cref{thm:main} by induction on~$d$ simultaneously over all admissible instances. The base case $d = 0$ is immediate since $n = 0$ and $\Phi(S) = 0$. Suppose \Cref{thm:main} fails and choose a counterexample minimizing the triple $(d, \mu(C), G(C))$ lexicographically. Complementing coordinates as needed, we assume without loss of generality that all coefficients in this minimal counterexample satisfy $\alpha_i = 1$.

To \emph{restrict} an instance, we impose affine equations on~$S$ and then remove redundant coordinates.
The equations define a~nonempty affine subspace $U \subseteq S$.
On~$U$, some coordinates may become constant or agree up to negation, which an~admissible instance does not allow.
We therefore retain only $n'$~coordinates, possibly complemented, that still determine every point of~$U$.
Writing the points of~$U$ in these coordinates gives an~affine subspace $S' \subseteq \F_2^{n'}$ and an~affine bijection $\pi \colon U \to S'$.
We require that the induced target $f'=f\circ\pi^{-1}$ and the restricted circuit~$C'$ form an admissible instance on~$S'$.
Let $d'=\dim S'$. Since $\pi$~preserves dimension, we always have $d'=\dim U \le d$. A restriction is \emph{proper} if $d'<d$, that is, if $U \ne S$. We define the \emph{cost} of a~restriction as the decrease in the potential~$\Phi$:
\begin{equation}\label{eq:cost}
	\Phi(S) - \Phi(S') = 6(d - d') - 2(n - n').
\end{equation}
If we apply several restrictions one after another, their costs add up.
Recall that $\mu(C)=G(C)+I(C)$, so eliminating a~gate or a~used input decreases~$\mu$ by~$1$.
We use two rules throughout the proof.
\begin{enumerate}
	\item \emph{Paying the cost of a proper restriction yields a contradiction.} If the restricted circuit~$C'$ satisfies $\mu(C) - \mu(C') \ge \Phi(S) - \Phi(S')$, then applying the induction hypothesis in dimension $d' < d$ gives
	\[
		\mu(C) \ge \mu(C') + \Phi(S) - \Phi(S') \ge \Phi(S) - 11,
	\]
	contradicting the choice of counterexample.
	\item \emph{Any restriction of cost at most $\mu(C) + 1$ preserves nonaffinity of the target.} Indeed, $\Phi(S') \ge \Phi(S) - \mu(C) - 1 > 10$. By \Cref{lem:affine}, $f'$ is nonaffine on~$S'$. Since $\pi$ is an affine bijection, $f$ is nonaffine on~$U$ and hence on every affine subspace of~$S$ containing~$U$. In particular, each such subspace contains an accepting point, that is, a point where $f=1$.
\end{enumerate}
To apply either rule, we do not need to know the exact cost of a~restriction: it is enough to show that the cost is at most some number~$c$, and then to eliminate at least $c$~nodes for the first rule or to check that $c \le \mu(C)+1$ for the second.
We derive such upper bounds in \Cref{sec:cost} and count the nodes we can eliminate in \Cref{sec:simplification}.

\subsection{Substitutions}\label{sec:cost}

A \emph{substitution} imposes a single affine equation $p(x) = b$ on the current affine space~$S$, where $p \colon S \to \F_2$ is a~nonconstant parity. Both values $b \in \F_2$ are consistent, splitting~$S$ into two parallel affine halves
\[
	U_b = \{x \in S \mid p(x) = b\}, \qquad b \in \F_2,
\]
each of dimension $d - 1$. When we impose several equations sequentially, nonconstancy is verified on the \emph{current} subspace at each step.

\subsubsection{Three Types of Substitutions}

We record the immediate effects of a substitution on the space (defined over~$\F_2$) and the modular test (evaluated over~$\F_3$), before accounting for secondary relations forced by the existing defining equations of~$S$.

\begin{description}
	\item[Bit fixing.] $x_i \gets b$.
	Substitute~$b$ for~$x_i$ in every defining equation of~$S$ and delete coordinate~$i$. In the test, drop the term $\alpha_i x_i$ and update the residue to $r' = r - \alpha_i b$. Reinserting~$b$ in position~$i$ uniquely recovers each point of~$U_b$. This loses one dimension and one coordinate, at an initial cost of $6 - 2 = 4$.

	\item[Projection.] $x_i \gets x_j \oplus b$ \quad $(i \ne j)$.
	Substitute $x_j \oplus b$ for~$x_i$ in every defining equation and delete coordinate~$i$. Projection remains bijective on~$U_b$. The integer identity $x_j \oplus b = b + (-1)^b x_j$ gives
	\[
		\alpha'_j = \alpha_j + (-1)^b \alpha_i, \qquad r' = r - b\alpha_i.
	\]
	For exactly one value of~$b$, we have $\alpha'_j \ne 0$ and retain $x_j$ at an initial cost of~$4$. For the other value, the pair \emph{cancels} ($\alpha'_j = 0$). Although $x_j$ disappears from the modular sum, the defining equations and the circuit may still depend on it. We explain below how to eliminate it.

	\item[General parity equation.] $c \oplus \bigoplus_{i \in J} x_i = b \; (|J| \ge 3)$.
	Append this equation to the defining system of~$S$ while leaving all terms of the test and~$r$ unchanged. The dimension drops by~$1$ at an initial cost of~$6$. Because even a long parity may agree on~$S$ with a single coordinate or a two-variable parity up to negation, we still check for induced bit fixings and projections.
\end{description}

For example, on the full cube with unit coefficients, setting $x = y$ replaces $x + y$ by $-y$ at cost~$4$. Setting $x = 1 - y$ replaces $x + y$ by~$1$ and shifts the residue to $r-1$. If we then fix~$y$ and delete both coordinates, the total cost is $6 \cdot 2 - 2 \cdot 2 = 8$.

\subsubsection{Normalizing the Test and the Space}\label{sec:normalize-test}

\paragraph{Identifying all consequences of an equation.}
A nonconstant affine bit~$q$ becomes constant on~$U_b$ if and only if $q = p$ or $q = 1 - p$ on~$S$, because its linear part must vanish on the codimension-one kernel of the linear part of~$p$, and over~$\F_2$ a hyperplane has a unique nonzero annihilating linear form. Applying this observation to individual coordinates $x_i$ and pairwise sums $x_i \oplus x_j$ (which can be checked via row reduction over~$\F_2$) yields two structural consequences:
\begin{itemize}[nosep]
	\item At most one coordinate becomes constant on~$U_b$; if so, it is deleted by bit fixing.
	\item Two coordinates \emph{collide} if they become equal or complementary on~$U_b$. Exactly the same pairs collide on~$U_0$ and~$U_1$. Colliding pairs are pairwise disjoint (two partners of $x_i$ would already agree up to negation on~$S$), and a coordinate that becomes constant cannot belong to any colliding pair.
\end{itemize}
For each colliding pair, we apply the projection rule with the sign forced on~$U_b$. We count any coordinate or pair specified by the substitution itself only once. These forced replacements cost no further dimension. Each colliding pair \emph{survives} as a single term on one half and \emph{cancels} on the other.

\paragraph{Eliminating cancelled pairs.}
When a pair cancels, we remove both terms from the sum and remember one bit of the pair. Fixing this bit later will also fix its partner. Until we have processed all \emph{remembered bits}, we work on a subspace of the original~$S$. At every stage, each original coordinate is a constant or agrees up to negation with a surviving coordinate or a remembered bit. The surviving coordinates alone need not yet determine the point uniquely.

\paragraph{Bounding the cost.}
Let $t \in \{0,1\}$ be the number of coordinates that become constant, and let $s_b$ and $c_b$ denote the numbers of surviving and cancelling pairs on~$U_b$, respectively. Reserving $6$ units for each remembered bit still to be fixed, we define the cost bound
\begin{equation}\label{eq:bound}
	B_b(p) = 6 - 2t - 2s_b + \underbrace{(6 - 4)}_{\text{per cancelled pair}} c_b.
\end{equation}
The equation costs~$6$ units, and each deleted coordinate saves~$2$. In particular, a cancelling pair removes two coordinates but leaves one bit to be fixed, for a net cost of $6-4=2$. Since $s_0 = c_1$ and $s_1 = c_0$, the bounds $B_0(p)$ and $B_1(p)$ are even integers with
\begin{equation}\label{eq:average}
	\frac{B_0(p) + B_1(p)}{2} = 6 - 2t =
	\begin{cases}
		4 & \text{if $p$ agrees with a coordinate up to negation on $S$},\\
		6 & \text{otherwise}.
	\end{cases}
\end{equation}
These quantities bound the final cost for the two choices of the \emph{first} equation; the actual cost after completion may be strictly smaller.

\paragraph{Sufficiency of six units per remembered bit.}
At any intermediate stage, let~$U$ be the current subspace, $m$ the number of terms remaining in the sum, and~$h$ the number of remembered bits yet to be fixed, and track the potential
\[
	6(d - \dim U) - 2(n - m) + 6h.
\]
Immediately after imposing $p = b$ and resolving all collisions, this quantity equals $B_b(p)$ in~\eqref{eq:bound}. Take one remembered bit off the list, releasing $6$ units. If it is already constant on~$U$, the potential drops by~$6$. Otherwise, fix it to one of its two values and repeat the collision analysis for the $m$ surviving terms. This works even if the remembered bit agrees up to negation with a surviving coordinate. All we need is that the surviving coordinates are nonconstant and pairwise distinct up to negation on~$U$.

By~\eqref{eq:average}, we can choose a half whose cost bound is at most~$6$, including the allowance for any newly cancelled pairs. The potential therefore never increases.

Each nonconstant equation strictly decreases $\dim U$, and skipping a constant strictly decreases~$h$, so the procedure terminates with $h = 0$. Upon termination, every original coordinate is constant or a literal of a retained coordinate, making the projection to the retained coordinates injective on~$U$. Substituting these expressions into the defining equations and discarding redundant equations produces an admissible image~$S'$ whose restriction cost~\eqref{eq:cost} equals the final value of the potential, hence is at most $B_b(p)$. We call this procedure \emph{completing} the substitution.

\paragraph{Example of a forced collision.}
Let $S = \{(x,y,z) \in \F_2^3 \mid x \oplus y \oplus z = 0\}$ ($d = 2$, $n = 3$) with target $x + y + z = r$. The single bit fixing $x \gets b$ simultaneously forces $y$ and $z$ to collide:
\begin{center}
	\begin{tabular}{@{}cllcc@{}}
		\toprule
		$b$ & Forced relation & Test after substitution & Final $(d',n')$ & Cost\\
		\midrule
		$0$ & $y = z$     & $\ind{-y = r}$ & $(1,1)$ & $6 - 4 = 2$\\
		$1$ & $y = 1 - z$ & $\ind{2 = r}$  & $(0,0)$ & $12 - 6 = 6$\\
		\bottomrule
	\end{tabular}
\end{center}
In the second row, simply discarding~$y$ and~$z$ would collapse a line onto a point. Fixing~$y$ first makes the projection injective.

\paragraph{Example of a second round of normalization.}
Add a free bit~$w$ to the preceding space ($d = 3$, $n = 4$) and test $w + x + y + z = r$. Imposing $w \gets 1 - x$ cancels $(w,x)$, leaving $\ind{y + z = r - 1}$. The first equation costs $6-4=2$ before we reserve~$6$ units for the remembered bit~$x$, so the initial bound is~$8$.

Here $x$ has already disappeared from the sum, so we cannot count its removal again. Setting $x=0$ forces $y=z$ and removes one more term, at an additional cost of $6-2=4$. Setting $x=1$ makes $y$ and $z$ cancel, so we must also fix~$y$, at a combined additional cost of $6-4+6=8$. We choose $x=0$ and obtain the test $\ind{-y=r-1}$ on a line. The total cost is $2+4=6$, two units below the initial bound.

\paragraph{Omitting a cancelled pair without fixing it.}
Suppose a pair cancels on~$U_b$. We can omit it immediately if the remaining circuit uses neither bit and the projection away from the pair is injective on~$U_b$. This saves the~$6$ units reserved for fixing the remembered bit in~\eqref{eq:bound}. Indeed, subsequent restrictions preserve injectivity, and the usual completion procedure recovers every coordinate outside the omitted pair.

\subsection{Circuit Simplification}\label{sec:simplification}

\subsubsection{Normalization and Elementary Simplifications}\label{sec:normalization}

Fix a topological ordering of the nodes of~$C$ with all inputs placed first. In a minimal counterexample, every gate reaches the output and is nonconstant on~$S$ (otherwise it could be discarded). Moreover, no gate agrees up to negation on~$S$ with an earlier node. Replacing the gate by that earlier node would eliminate a gate while adding at most one used input, strictly decreasing $(\mu(C), G(C))$ lexicographically. Hence every gate is an $\mathrm{XOR}$ or $\AND$ with two distinct predecessors. We call such a circuit \emph{normalized}. Any rewiring that preserves the function computed on~$S$ as well as $G(C)$ and $I(C)$ produces another minimal counterexample, which is automatically normalized.

By \Cref{sec:rules}, the output of~$C$ is nonaffine on~$S$, so $C$ must contain at least one $\AND$ gate. Let $M = DE$ be the \emph{first} $\AND$ gate in our topological order; all gates preceding~$M$ are $\mathrm{XOR}$ gates. We use $D$ and $E$ both for the two predecessor nodes of~$M$ and for the Boolean signals carried on the corresponding incoming wires (including wire negations). Thus $D = 0$ blocks~$M$, whereas $D = 1$ allows us to replace~$M$ by~$E$.

\paragraph{Action of substitutions on the circuit.}
After completing a substitution, each forced constant, as well as each forced equality of two nodes up to negation, may be propagated through the circuit; we often defer some replacements to simplify accounting.
\begin{description}
	\item[Bit fixing.]
	Replace every wire leaving~$x_i$ by the prescribed constant, respecting wire negations. If $x_i$ was used, we save one input. Each successor now depends on at most one argument and can be eliminated. In particular, a blocking constant turns an $\AND$ gate into a constant.

	\item[Projection.]
	Redirect every wire leaving~$x_i$ to~$x_j$, inverting its polarity when $b = 1$. If both inputs were used, $I(C)$ drops by~$1$; if only~$x_i$ was used, $x_j$ takes its place. Any gate that subsequently receives both inputs from the same node computes a constant or a literal and is eliminated.

	\item[Parity equation.]
	If the equation fixes an $\mathrm{XOR}$ gate~$H$ with predecessors $A$ and $B$, replace every outgoing wire of~$H$ by the constant. Furthermore, $A$ and $B$ now agree up to negation, so redirecting the outgoing wires of the later node to the earlier one with the appropriate polarity introduces no cycles and eliminates at least one of $A, B$ in addition to~$H$. If both $A$ and $B$ are $1$-nodes, neither remains needed and three nodes are saved in total.
\end{description}
Subsequent normalization steps from \Cref{sec:normalize-test} operate via the same wire replacements; in particular, fixing a cancelled pair during completion never introduces new gates. We may retain the original input names throughout intermediate rewritings and substitute their final constants or literals at the end, which cannot increase~$I$.

\subsubsection{Counting Constant Wires}\label{sec:marks}

If two wires become constant and enter the same gate, counting one eliminated gate per wire would count that gate twice. To avoid this, we place \emph{marks} on selected wires carrying constants. When a fixed node is deleted, constants are placed on all its outgoing wires, though we may choose to mark only a subset of them, treating unmarked constants as ordinary arguments until final cleanup. During propagation, we track the sum
\[
	(\text{net decrease in } G + I) \quad + \quad (\text{number of unprocessed marks}).
\]
We process gates with incoming marks in topological order. At a $k$-gate, we consume all incoming marks. The following table gives the change in the sum, including one unit for deleting the gate itself.
\begin{center}
	\begin{tabular}{@{}llc@{}}
		\toprule
		Incoming marks & Action & Net gain\\
		\midrule
		One, nonblocking & Bypass gate by the other argument (up to negation) & $1 - 1 = 0$\\
		Two & Replace gate by a constant and mark all $k$ uses & $1 + k - 2 = k - 1$\\
		One, blocking an $\AND$ & Replace gate by a constant and mark all $k$ uses & $1 + k - 1 = k$\\
		\bottomrule
	\end{tabular}
\end{center}
For instance, two marks colliding at a $1$-gate yield one removed gate and one new mark (net gain~$0$), whereas meeting at a $2$-gate yields an extra unit of gain.

The sum never decreases as long as every gate awaiting processing has outdegree $k \ge 1$. This holds when we rewrite a node together with all its ancestors and then propagate marks outward, since no external gate feeds the rewritten subgraph. If we delete other gates directly, we check that two marks cannot meet at a gate left with outdegree~$0$. A single mark at such a gate still gives a net gain of~$0$.

Once the sum reaches the cost of a proper restriction, we finish propagating the marks. If none remain, the eliminated nodes cover the cost. Otherwise, a single mark remains on the output wire, so the cost is at most $\mu(C)+1$ and the output is constant on the restriction. Both outcomes contradict \Cref{sec:rules}.

\subsubsection{Reversing a Path of XOR Gates}\label{sec:reverse}

Fixing an~$\mathrm{XOR}$ gate~$H$ usually saves two nodes: $H$~itself and one of its two predecessors, since the predecessors become equal up to negation.
Sometimes we can save a~third node.
Knowing the value of $H = B \oplus x$, we can compute~$B$ from~$x$ rather than from its own predecessors, and continue in the same way backward along a~path of $\mathrm{XOR}$ gates.
If the path starts at a~gate with a~predecessor that has no other uses, this predecessor is no longer needed.

\paragraph{Example with three gates.}
On the full cube, consider the $\mathrm{XOR}$ path $A \to B \to H$ defined by
\[
	A = x_1 \oplus x_2, \qquad B = A \oplus x_3, \qquad H = B \oplus x_4,
\]
where only~$A$ uses~$x_1$. The other inputs have outside uses, omitted from the diagram. Let $U, V, W$ be the external destinations of $A, B, H$, respectively. Imposing $H = 1$ allows the following transformation.

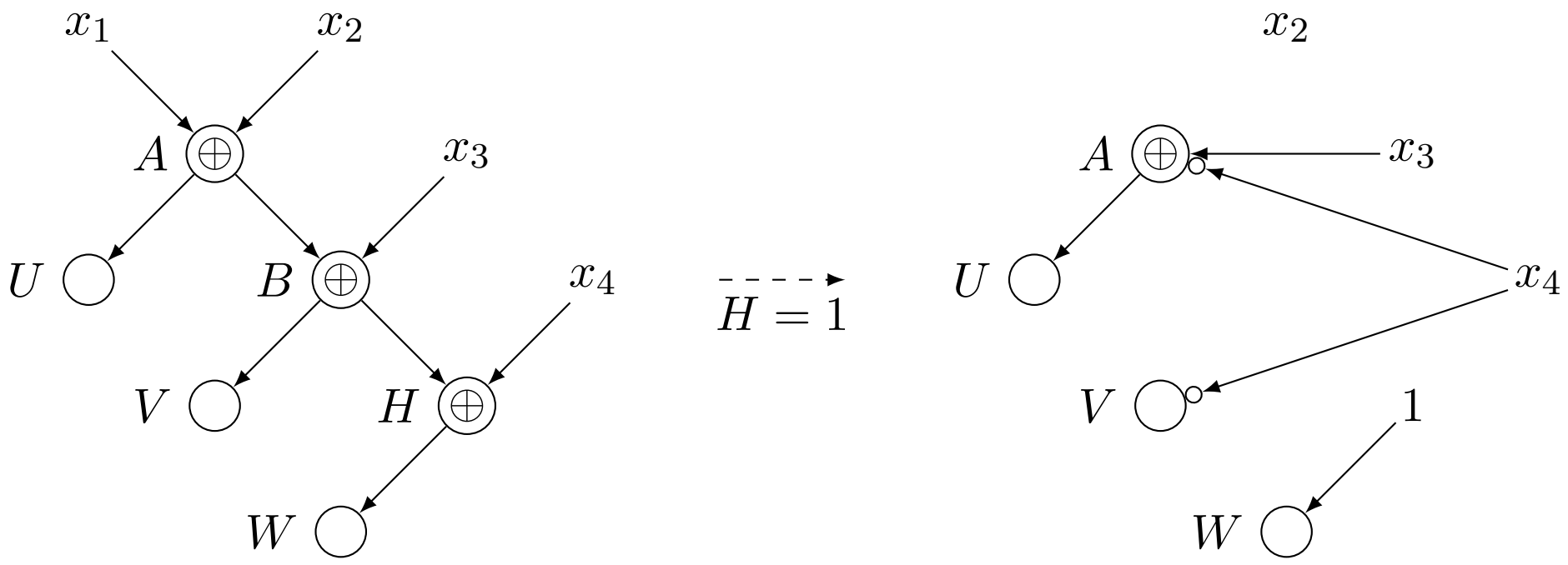
\begin{center}
	\begin{tikzpicture}
		\begin{scope}
			\foreach \x/\y [count=\n] in {0/6, 2/6, 3/5, 4/4}
			  \node[input] (\n) at (\x, \y) {$x_{\n}$};
			\foreach \x/\y/\name/\op in {1/5/A/\oplus, 2/4/B/\oplus, 0/4/U/~, 1/3/V/~, 3/3/H/\oplus, 2/2/W/~}
			  \node[gate, label=left:$\name$] (\name) at (\x, \y) {$\op$};
			\foreach \s/\t in {1/A, 2/A, A/U, A/B, 3/B, B/V, B/H, 4/H, H/W}
			  \draw[wire] (\s) -- (\t);
		\end{scope}

		\path (5,4) edge[dashed, ->] node[below] {$H=1$} (6,4);

		\begin{scope}[xshift=75mm]
			\foreach \x/\y/\n in {2/6/2, 3/5/3, 4/4/4}
				\node[input] (\n) at (\x, \y) {$x_{\n}$};
			\node[input] (1) at (3, 3) {$1$};
			\foreach \x/\y/\name/\op in {1/5/A/\oplus, 0/4/U/~, 1/3/V/~, 2/2/W/~}
				\node[gate, label=left:$\name$] (\name) at (\x, \y) {$\op$};
			\foreach \s/\t in {A/U, 3/A, 1/W}
				\draw[wire] (\s) -- (\t);
			\foreach \s/\t in {4/V, 4/A}
				\draw[negwire] (\s) -- (\t);
		\end{scope}
	\end{tikzpicture}
\end{center}

\Needspace{6\baselineskip}
\begin{enumerate}[label=\arabic*.,itemsep=.2\baselineskip]
	\item Route the constant~$1$ directly to~$W$, eliminating the last $\mathrm{XOR}$ gate~$H$.
	\item Solve $1 = B \oplus x_4$ for~$B$ and send $\neg x_4$ to~$V$ via a single negated wire.
	\item Solve $B = A \oplus x_3$ for~$A$ and send $x_3 \oplus \neg x_4$ to~$U$ using a single $\mathrm{XOR}$ gate. The original computation $x_1 \oplus x_2$ is discarded, so~$x_1$ loses its sole use.
\end{enumerate}
Thus we save two gates and one used input, decreasing~$\mu$ by~$3$ before counting any marks from~$H$. The equation $x_1 \oplus x_2 \oplus x_3 \oplus x_4 = 1$ causes no collisions and costs~$6$. The coordinate~$x_1$ remains in the modular sum even though the circuit no longer uses it.

\paragraph{General rule.}
We say that~$H$ \emph{admits a path reversal} if there exists an $\mathrm{XOR}$ gate $R_0 \ne H$ having a $1$-node~$P$ as a predecessor such that there is a \emph{unique} directed path from~$R_0$ to~$H$ (counting parallel wires separately), and every node on this path is an $\mathrm{XOR}$ gate. Write this path and its side inputs as
\[
	R_0 \to R_1 \to \cdots \to R_j = H, \qquad R_i = R_{i-1} \oplus L_i \quad (1 \le i \le j),
\]
absorbing wire negations into the side signals~$L_i$. The gates on the path may have arbitrary external uses. Under the assignment $H = h$, we reconstruct all external outputs of the path in reverse order via
\[
	R_{j-1} = h \oplus L_j, \qquad R_{i-1} = R_i \oplus L_i \quad (i = j-1, \ldots, 1).
\]
Since the first equality requires only a wire, $j - 1$ $\mathrm{XOR}$ gates replace the original $j + 1$ gates, and discarding~$P$ yields a third saved node for either value $h \in \F_2$.

\paragraph{Acyclicity.}
If any path gate fed some side input~$L_i$ even indirectly, following the path from~$R_0$ to that gate, traversing through~$L_i$ into the side wire of~$R_i$, and continuing to~$H$ would produce a second directed path from~$R_0$ to~$H$. Hence no side input depends on any path gate, nor on~$P$ (whose only outgoing wire entered~$R_0$). Computing all side inputs and their ancestors first, then recovering $R_{j-1}, \dots, R_0$, and preserving the relative topological order of all remaining gates therefore creates no cycles.

\subsubsection{Fixing a Parity}\label{sec:parity}

For a used input or a gate~$H$ preceding~$M$, let $K(H)$ consist of~$H$ and all its ancestors. Every gate in $K(H)$ is an $\mathrm{XOR}$ gate. We want to fix~$H$ and cover as much of the restriction cost as possible within $K(H)$. Each wire leaving~$H$ then supplies a mark toward the remaining cost.

Sometimes two equations leave less to pay than one. Consider $H = (x \oplus y) \oplus z$ on the full cube with unit coefficients, where all three inputs have outside uses. Imposing $x = y$ and $z = c$ (cost~$4$ each) eliminates both $\mathrm{XOR}$ gates, replaces~$y$ by~$x$ and~$z$ by~$c$, and lets us mark an external wire of~$z$. The remaining cost is at most
\[
	\underbrace{8}_{\text{two equations}}
	- \underbrace{2}_{\mathrm{XOR}\text{s}}
	- \underbrace{2}_{\text{inputs } y, z}
	- \underbrace{1}_{\text{outside mark from } z} = 3
\]
before counting marks from~$H$. In comparison, imposing just $H = c$ costs~$6$. We save only two nodes by eliminating~$H$ and identifying $x \oplus y$ with~$z$ up to negation, leaving~$4$ units to pay.

We may prefer one value~$h$ of~$H$, for instance to block an $\AND$ gate. The following lemma gives a stronger bound on the remainder if we obtain the other value.

\begin{lemma}\label{lem:parity}
	Let $H$ be a used input or a gate before~$M$, and let $h \in \F_2$ be the requested value. We can make~$H$ constant by a proper restriction and rewrite~$K(H)$ using only its original input names, preserving the value of every wire leaving~$K(H)$ on the restricted space. We mark all outgoing wires of~$H$ and may also mark other constant wires leaving~$K(H)$.

	Let $R$ be the cost of the restriction minus the net number of nodes saved in~$K(H)$ and minus the number of outgoing marks \emph{other than those from~$H$}. In each applicable row of the table, we can achieve at least one of the two outcomes.
	\begin{center}
		\begin{tabular}{@{}lcc@{}}
			\toprule
			Hypotheses & $H = h$ & $H = 1 - h$\\
			\midrule
			Always & $R \le 3$ & $R \le 2$\\
			\shortstack[l]{Both predecessors of~$H$ are $2^+$-nodes, at least one is a gate,\\
				and $H$ admits no path reversal} & $R \le 2$ & $R \le 1$\\
			\bottomrule
		\end{tabular}
	\end{center}
	If both predecessors of~$H$ are $2^+$-inputs, we can achieve $R \le 2$ for some value of~$H$.
\end{lemma}

\begin{proof}
	We prove the first row by induction on the number of gates in~$K(H)$. The second row and the final assertion will follow from the same argument. We set aside the marks from~$H$ throughout, so they never enter the computation of~$R$.

	For the induction we allow $\mathrm{XOR}$ circuits with several output wires and require every gate to reach an output. Parallel wires count separately for both outdegrees and directed paths. During the recursion we keep the original input names. By \Cref{sec:cost}, each name represents a constant or a literal of a current coordinate, and several names may represent the same bit. We count an input as saved only when it loses all its uses. Replacing the remaining names by their final literals or constants cannot increase~$I$. None of our rewritings increases~$G$.

	In a recursive call, $H$ may already be constant on the current space. In that case we allow the identity restriction and mark all uses of~$H$, giving $R \le 0$. At the top level, normalization ensures that $H$ is nonconstant, so the restriction will be proper.

	If $H$ is a nonconstant input, choose $H = h$ when $B_h(H) \le 4$. Otherwise, evenness and~\eqref{eq:average} give $B_{1-h}(H) \le 2$, since $H$ represents a coordinate up to negation. Deleting the input saves one unit, giving $R \le 3$ in the first case and $R \le 1$ in the second.

	\paragraph{Direct saving of three nodes.}
	For a nonconstant gate~$H$, the even bounds $B_0(H)$ and $B_1(H)$ average at most~$6$ by~\eqref{eq:average}. Suppose we can save three nodes in~$K(H)$ for either value of~$H$. If $B_h(H) \le 6$, choose $H=h$, giving $R \le 3$. Otherwise $B_{1-h}(H) \le 4$, so choosing $H=1-h$ gives $R \le 1$. We can save these three nodes if both predecessors of~$H$ are $1$-nodes, by discarding them along with~$H$, or if~$H$ admits a path reversal, by \Cref{sec:reverse}.

	\paragraph{Tree decomposition and fixing the leaves.}
	Suppose neither of these two simplifications applies. The gates in~$K(H)$ with a \emph{unique} directed path to~$H$ form a tree rooted at~$H$, where we count the empty path from~$H$ to itself. Indeed, each nonroot gate in this set has exactly one outgoing wire leading toward~$H$. We call the wires entering the tree from outside its \emph{leaves}. A single node outside the tree (a \emph{source}) may supply several leaves.

	Every node feeding a tree gate has outdegree at least~$2$, with at most one exception. Indeed, a $1$-node feeding a nonroot tree gate would give a path reversal, and two $1$-nodes feeding~$H$ would allow the other direct saving. Let $\varepsilon \in \{0,1\}$ count the $1$-node predecessors of~$H$.

	Set the tree aside and treat its leaves as output wires of the remaining circuit. We will fix each source recursively and then propagate marks through the tree. First suppose $\varepsilon=0$.
	\begin{itemize}[nosep]
		\item Fixing a source costs at most~$3$ units before counting its own marks. It supplies at least~$2$ marks, leaving at most~$1$ unit per source.
		\item Each nonroot tree gate receives two marks and emits at least two. Counting the gate itself, we gain at least one unit.
		\item At the root we exchange two marks for the deletion of~$H$. Since we set aside the marks from~$H$, this adds one unit to~$R$.
	\end{itemize}
	If $\varepsilon=1$, the exceptional node supplies one fewer mark than budgeted, whether it is a source or a nonroot tree gate. A tree with~$g$ gates has $2g-(g-1)=g+1$ leaves. Writing $s$ for the number of distinct sources, we obtain
	\[
		R \le \underbrace{s}_{\text{sources}}
		- \underbrace{(g - 1)}_{\text{nonroot gates}}
		+ \underbrace{1}_{\text{root}} + \varepsilon
		\le 3 + \varepsilon.
	\]
	We will reduce this bound to $2+\varepsilon$ and, except when $H$ has two input predecessors, save one more unit if we obtain $H=1-h$.

	\medskip
	\noindent
	\begin{minipage}[c]{.57\linewidth}
		\paragraph{Case of a repeated source.}
		If a source supplies more than one leaf, then $s\le g$. Fixing it just once gives $R \le 2+\varepsilon$.

		\medskip
		\small Dashed wires indicate outside uses. The shaded tree has four leaves but only three sources. The bound is $3-2+1=2$.
	\end{minipage}\hfill
	\begin{minipage}[c]{.4\linewidth}
		\centering
		\begin{tikzpicture}
			\draw[rounded corners=3pt,fill=black!4,draw=black!40]
				(-.6,-.45) rectangle (4.6,1.65);
			\node[font=\small] at (2,1.15) {tree};

			\node[input] (x) at (0,3.7) {$x$};
			\node[input] (z) at (4,3.7) {$z$};
			\node[gate,label=right:{\small\shortstack[l]{shared\\source}}] (R) at (2,2.65) {$\oplus$};
			\node[gate] (A) at (0,1.05) {$\oplus$};
			\node[gate] (B) at (4,1.05) {$\oplus$};
			\node[gate,label=right:$H$] (H) at (2,0) {$\oplus$};

			\foreach \x in {1.5,2.5}
				\draw[wire] (\x,3.7) -- (R);
			\foreach \s/\t in {x/A,z/B,R/A,R/B,A/H,B/H}
				\draw[wire] (\s) -- (\t);
			\foreach \s/\dx in {x/-.7,z/.7,A/-.9,B/.9}
				\draw[wire,dashed] (\s) -- ++(\dx,-.75);
			\foreach \x in {1.25,2,2.75}
				\draw[wire] (H) -- (\x,-1.05);
			\node[font=\small] at (2,-1.35) {three uses};
		\end{tikzpicture}
	\end{minipage}
	\medskip

	To justify adding the contributions of the sources, always choose the earliest remaining source in the current topological order. Apply the induction hypothesis to it and its ancestors. Each call involves fewer gates than the original one, since the tree is absent and the gate count never increases. Discard unused gates in the rewritten subgraph and propagate marks up to the leaves and the other output wires before choosing the next source.

	Each later source and its successors lie outside the rewritten subgraph. Bypassing a successor replaces one use of the source by the successor's $k\ge 1$ outgoing wires. We transfer all uses of a bypassed source to its replacement and mark all uses of a fixed source. Thus each source's original leaves are either all marked or supplied, up to negation, by a single node of at least the original outdegree. By \Cref{sec:marks}, savings never decrease and no mark is counted twice.

	If two sources merge or all leaves of a source become marked before its turn, the number~$q$ of calls on the sources satisfies $q \le s-1 \le g-1$. Thus $R \le q-(g-1)+1+\varepsilon \le 1+\varepsilon$ for either value of~$H$. We also save at least one unit if a source is already constant when we reach it.

	Otherwise each source still supplies its original leaves up to known negations. At least one source occurs an odd number of times, since $H$ was initially nonconstant. When only one such source remains, its value determines~$H$. All earlier sources are fixed, and the remaining sources of even multiplicity cancel. Request the value giving $H=h$. If we obtain the opposite bit, the induction hypothesis saves the extra unit.

	\paragraph{Case of pairwise distinct sources.}
	Suppose now that all $g + 1$ leaves have distinct sources. Every source must then be an input: otherwise the topologically latest gate in~$K(H)$ outside the tree would have at least two paths to~$H$ and hence would send at least two wires into the tree.

	Choose a tree gate $B = x \oplus y$ (up to negation) with both incoming wires among the leaves. At least one of $x,y$ has another use, since they cannot both be $1$-nodes. That use lies outside~$K(H)$, as the leaves have distinct sources and there are no other gates in~$K(H)$ besides the tree gates. We can make~$B$ constant with at most two units left to pay before counting its own marks.
	\begin{itemize}[nosep]
		\item If $B$ is already constant, mark its uses (cost~$0$). If exactly one of $x, y$ is constant, fix the other at cost at most~$4$ by~\eqref{eq:average}, removing that input and~$B$ (leaving at most $4 - 2 = 2$).
		\item Otherwise, $x$ and $y$ represent distinct nonconstant coordinates up to negation. If either bound $B_b(B)$ is at most~$4$, choose that value, identify~$x$ and~$y$, and remove~$B$ (leaving at most $4 - 2 = 2$).
		\item Otherwise $B_0(B)=B_1(B)=6$. Choose the value at which the two coordinates represented by $x$ and $y$ cancel in the current sum. Completion fixes both inputs within cost~$6$. We eliminate $B,x,y$ and mark one outside wire of~$x$ or~$y$, leaving at most $6-3-1=2$.
	\end{itemize}
	If $B=H$, the bound $R \le 2$ suffices for either outcome in the first row and proves the final assertion of the lemma. If $B \ne H$, then $x$ and $y$ both have outdegree at least~$2$. Before counting the marks from~$B$, we had allowed three units, one per input and one for exchanging their marks for~$B$. Using at most two restores the bound $R \le 2+\varepsilon$.

	At least one other leaf remains, and each remaining input occurs exactly once. Fix these inputs in any order. At the last one, request the bit giving $H=h$. If that input is already constant or we obtain the opposite bit, we save at least one more unit, as required.

	\paragraph{Second row of the table.}
	Under the hypotheses of the second row, neither direct saving applies and $\varepsilon=0$. In the original normalized circuit, the topologically latest gate among the predecessors of~$H$ cannot feed the other predecessor. It therefore has a unique path to~$H$ and belongs to the tree. Thus $g\ge 2$, excluding $B=H$. We obtain $R \le 2$ for $H = h$ and $R \le 1$ for $H = 1 - h$.
\end{proof}

For a $k$-gate~$H$, the marks on its own outgoing wires now cover~$k$ units of~$R$. For example, for a $2$-gate in the first row, these marks cover the entire remainder if we obtain $1-h$ and leave at most one unit unpaid if we obtain~$h$.

\paragraph{An extra unit from blocking.}
Suppose we invoke \Cref{lem:parity} on a factor~$D$ of $M = DE$ with the blocking request $D = 0$, and suppose that $K(E) \setminus K(D)$ contains an input or a $2^+$-gate. If the outcome $D = 0$ is obtained, then propagation gains at least one additional unit beyond all marks already counted (including those leaving~$D$).

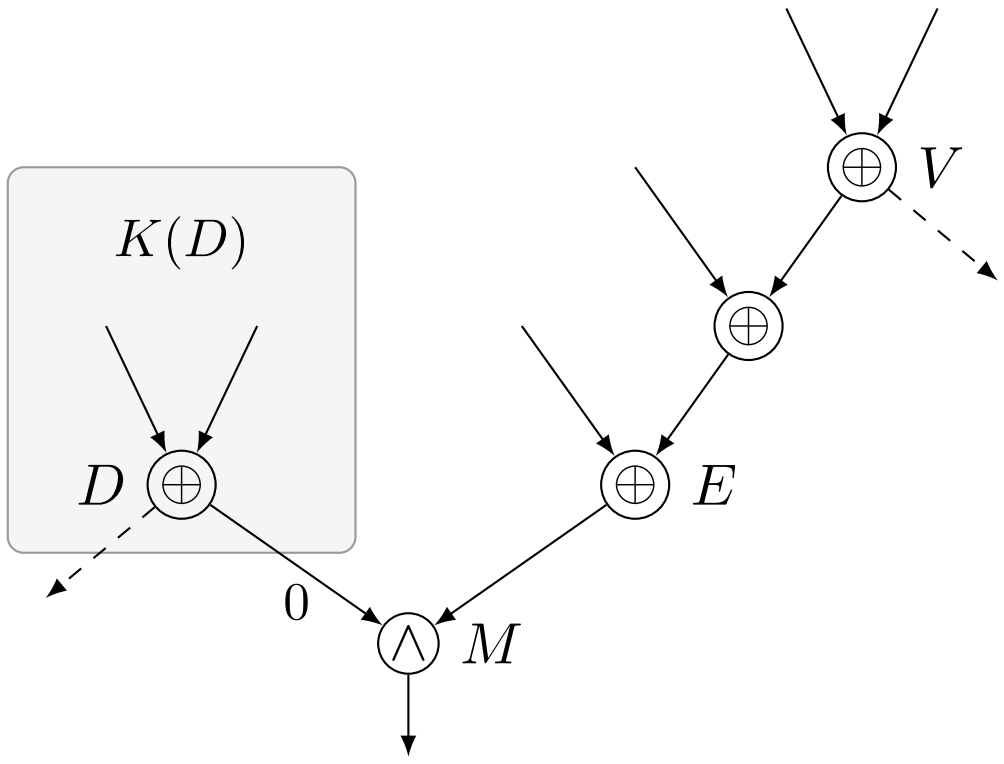
\begin{center}
	\begin{tikzpicture}
		\draw[rounded corners=3pt,fill=black!4,draw=black!40]
			(-1.15,.6) rectangle (1.15,3.15);
		\node[font=\small] at (0,2.65) {$K(D)$};

		\node[gate,label=left:$D$] (D) at (0,1.05) {$\oplus$};
		\node[gate,label=right:$V$] (V) at (4.5,3.15) {$\oplus$};
		\node[gate] (G) at (3.75,2.1) {$\oplus$};
		\node[gate,label=right:$E$] (E) at (3,1.05) {$\oplus$};
		\node[gate,label=right:$M$] (M) at (1.5,0) {$\land$};

		\foreach \x/\y/\t in {-.5/2.1/D,.5/2.1/D,4/4.2/V,5/4.2/V,3/3.15/G,2.25/2.1/E}
			\draw[wire] (\x,\y) -- (\t);
		\foreach \s/\t in {V/G,G/E,E/M}
			\draw[wire] (\s) -- (\t);
		\foreach \s/\dx in {D/-.9,V/.9}
			\draw[wire,dashed] (\s) -- ++(\dx,-.75);
		\draw[wire] (D) -- node[below,font=\small] {$0$} (M);
		\draw[wire] (M) -- ++(0,-.75);

		\node[anchor=west,font=\small,text width=7.2cm] at (6.2,1.725) {%
			Every path from $V \in K(E)\setminus K(D)$ to $E$ stays outside $K(D)$.
			Either the wire $E \to M$ is unmarked (so $D = 0$ blocks $M$ alone),
			or tracing marks back along the path reaches a $2^+$-gate that already
			gained a unit.%
		};
	\end{tikzpicture}
\end{center}

Propagate marks up to~$M$, leaving any newly fixed inputs outside~$K(D)$ unmarked for now. If the wire from~$E$ to~$M$ remains unmarked, the mark from~$D$ alone blocks~$M$. This gives a net gain of at least~$1$ by the table in \Cref{sec:marks}, since $M$ has positive outdegree.

Otherwise, choose a path from the indicated node $V \in K(E) \setminus K(D)$ to~$E$. The entire path lies outside~$K(D)$ because $K(D)$ contains all ancestors of its nodes. Each $\mathrm{XOR}$ gate on this path emits marks only after receiving two marks. Tracing the mark on $E \to M$ backward along the path, we find that~$V$ must have emitted a mark. It cannot be an input, since we left outside inputs unmarked. Thus $V$ is a $2^+$-gate and has already contributed at least one extra unit.

\subsection{Case Analysis}

We return to the minimal counterexample to \Cref{thm:main}. Recall that $M = DE$ is its first $\AND$ gate. We examine the outdegrees before~$M$, then its factors $D$ and $E$, and finally their predecessors. Each case assumes that all earlier cases have been excluded. The roles of $D$ and $E$ are interchangeable.

\paragraph{The first $\AND$ gate has a successor.}
A nonaffine output requires at least two used inputs and one gate, so $\mu(C) + 1 \ge 4$. By~\eqref{eq:average}, we can fix one used input at cost at most~$4$. The output remains nonaffine by \Cref{sec:rules}, so the circuit must have used at least two other inputs. Thus $I(C) \ge 3$. Combining three inputs requires at least two binary gates, so $\mu(C)+1 \ge 6$. We can now fix~$D$ at cost at most~$6$. On this restriction $M$ is either constant or equal to the affine bit~$E$, while the output remains nonaffine. Hence $M$ cannot drive the output wire and must have a successor.

\subsubsection{Outdegrees Before the First AND}

\begin{proofcases}[series=analysis]
	\item\label{case:three}
	\emph{There exists a $3^+$-input or a $3^+$-gate before~$M$.}

	Apply the first row of \Cref{lem:parity} to this node with either requested value. At most~$3$ units remain unpaid, and the node's own outgoing wires supply at least~$3$ marks, yielding a contradiction by \Cref{sec:marks}.

	\henceforth{Henceforth, every used node before~$M$ is a $1$-node or a $2$-node.}

	\item\label{case:two}
	\emph{Some $2$-gate~$H$ before~$M$ has two $2$-nodes as predecessors and admits no path reversal.}

	If at least one predecessor is a gate, the second row of \Cref{lem:parity} gives $R \le 2$. If both are inputs, the final assertion of the lemma gives the same bound since either value of~$H$ is acceptable. In either case, the two marks from~$H$ cover the remainder.

	\henceforth{Henceforth, every $2$-gate before~$M$ either has a $1$-node predecessor or admits a path reversal.}
\end{proofcases}

\subsubsection{The Factors of the First AND}

\begin{proofcases}[resume=analysis]
	\item\label{case:factor-two}
	\emph{At least one factor of~$M$ is a $2$-node.}

	Designate this factor as~$D$, choosing the topologically earlier factor if both are $2$-nodes. Then $E \notin K(D)$, as otherwise~$E$ would feed both~$M$ and a node on the path to~$D$, making~$E$ an earlier $2$-node.

	\begin{enumerate}[label=(\alph*),leftmargin=2em]
		\item \emph{$E$ is an input or a $2$-gate.}
		Invoke \Cref{lem:parity} on~$D$ with request $D = 0$. If $D = 1$ is obtained, the two marks from~$D$ pay the remaining $R \le 2$ units. If $D = 0$ is obtained, we have $R \le 3$, and the blocking argument of \Cref{sec:parity} supplies the missing third unit because $E \in K(E) \setminus K(D)$.

		\item \emph{$E$ is a $1$-gate.}
		Impose $D = b$ directly and complete the substitution. For $b = 0$, discarding $D, E, M$ and marking an outgoing wire of~$M$ saves~$4$ units; for $b = 1$, discarding $D, M$ and replacing~$M$ by~$E$ saves~$2$ units. If~$D$ is an input, then $B_0(D) + B_1(D) = 8$ and evenness ensures that either $B_0(D) \le 4$ or $B_1(D) \le 2$, paying the cost.

		If~$D$ is a gate, identifying its predecessors and marking its second outgoing wire increases the savings to~$6$ (at $b = 0$) and~$4$ (at $b = 1$), which again suffices since $B_0(D) + B_1(D) = 12$ and both bounds are even. Note that the second wire from~$D$ cannot enter~$E$: otherwise~$M$ would depend only on the two predecessors of~$E$ and could be replaced by a single binary gate, contradicting minimality. If that wire enters another $\mathrm{XOR}$ gate before~$M$, its single mark stops at that gate with nonnegative gain even if the gate has lost its last use; after~$M$, standard propagation applies.
	\end{enumerate}

	\henceforth{Henceforth, both factors of~$M$ are $1$-nodes.}

	\item\label{case:factor-input}
	\emph{Both factors of~$M$ are $1$-nodes, and at least one is an input.}

	Let $D$ be that $1$-input. At $D = 0$, discarding $D, E, M$ (even if $E$ is an input, it loses its unique use) and marking an outgoing wire of~$M$ gives~$4$ units; at $D = 1$, discarding $D, M$ and replacing~$M$ by~$E$ gives~$2$ units. As in \caseof{case:factor-two}, $B_0(D) + B_1(D) = 8$ forces a contradiction.

	\henceforth{Henceforth, $D$ and $E$ are both $\mathrm{XOR}$ $1$-gates.}

	\item\label{case:reverse}
	\emph{Some factor has two $1$-nodes as predecessors or admits a path reversal.}

	Call this factor~$D$. For either value $b \in \F_2$, we save~$3$ nodes in~$K(D)$ by \Cref{sec:normalization,sec:reverse}. At $D = 0$, also discarding $E, M$ and marking an outgoing wire of~$M$ yields~$6$ units; at $D = 1$, bypassing~$M$ by~$E$ yields~$4$ units. Since $B_0(D) + B_1(D) = 12$ and both bounds are even, one half pays its cost.

	\henceforth{Henceforth, neither factor admits a path reversal, and each has either two $2$-nodes or one $1$-node and one $2$-node as predecessors.}
\end{proofcases}

\subsubsection{The Cost of Blocking a Factor}\label{sec:eight}

We now analyze the two halves obtained by fixing either factor, say~$D$. The circuit has at least four gates ($D, E, M$, and a successor of~$M$) and at least three used inputs, so $\mu(C) + 1 \ge 8$. By \Cref{sec:rules}, if $B_b(D) \le 8$, the half $D=b$ contains an accepting point. Indeed, the target remains nonaffine even on the smaller space obtained by completing the substitution.

\Needspace{10\baselineskip}
\paragraph{Two remaining pairs of cost bounds.}
Fixing~$D$ directly and identifying its predecessors saves one predecessor in addition to~$D$, yielding the following guaranteed savings:
\begin{center}
	\begin{tabular}{@{}clc@{}}
		\toprule
		Value & Nodes and marks counted & Total\\
		\midrule
		$D = 0$ & $D$, one predecessor of~$D$, $M$, $E$, one mark from~$M$ & $5$\\
		$D = 1$ & $D$, one predecessor of~$D$, $M$ & $3$\\
		\bottomrule
	\end{tabular}
\end{center}
If either bound were at most the corresponding saving, we would have a contradiction. Thus $B_0(D) > 5$ and $B_1(D) > 3$. By normalization, $D$ agrees with no input up to negation ($t = 0$), so $B_0(D)$ and $B_1(D)$ are even integers summing to~$12$ by~\eqref{eq:average}. This leaves two possibilities. We justify the last column below.
\begin{center}
	\begin{tabular}{@{}cccl@{}}
		\toprule
		$B_0(D)$ & $B_1(D)$ & Half one unit short & Collisions upon fixing~$D$\\
		\midrule
		$6$ & $6$ & $D = 0$ & None\\
		$8$ & $4$ & $D = 1$ & One pair, cancelling at $D = 0$\\
		\bottomrule
	\end{tabular}
\end{center}

\paragraph{No pair cancels on the half that is one unit short.}
Let $T$ be the half $D=b$ on which the guaranteed saving falls one unit short of $B_b(D)$, and let $T^*$ be the opposite half. Recall that all coefficients in our minimal counterexample are~$1$. Suppose that a pair of coordinates $(x,y)$ cancels on~$T$.
\begin{itemize}[nosep]
	\item \emph{At least one of $x, y$ is used.}
	Completion fixes~$x$ and~$y$ within the cost bound. Identifying the predecessors of~$D$ saves an input only when both predecessors are inputs, since we keep the earlier node. In that case the predecessors themselves form a colliding pair. By disjointness, this pair either avoids $\{x,y\}$ or equals it. In the latter case fixing both inputs eliminates the second one as well. In all cases we save at least one additional input.

	\item \emph{Neither $x$ nor $y$ is used.}
	On~$T$ we have $y=1-x$. We claim that projection away from $(x,y)$ is injective on~$T$. Otherwise two distinct points of~$T$ would agree on all other coordinates, and their difference would flip precisely $x$ and $y$. Translation by this difference also preserves the parallel half~$T^*$, where $x=y$. Since $B_{1-b}(D) \le 8$, there is an accepting point in~$T^*$. Translating that point changes $x+y=2x$ modulo~$3$ but leaves the circuit output unchanged, a contradiction.

	By \Cref{sec:normalize-test}, we can therefore omit $(x,y)$ and reduce the cost bound by~$6$. The argument applies on either half where an unused pair cancels.
\end{itemize}

We have proved $c_b=0$, so~\eqref{eq:bound} gives $B_b(D)=6-2s_b$. In the first row $b=0$ and $B_0(D)=6$, so there are no collisions. In the second row $b=1$ and $B_1(D)=4$, so exactly one pair $(x,y)$ collides. It survives at $D=1$ and cancels at $D=0$. Thus $D = \ind{x = y}$ throughout~$S$, even if the predecessors of~$D$ compute long parities. At least one of $x,y$ is used, since otherwise omitting the pair at $D=0$ would lower the bound from~$8$ to~$2$.

\paragraph{Consequence for the other factor.}
If~$E$ has a $1$-node predecessor, discarding~$E$ at $D = 0$ frees that predecessor as well, providing a sixth unit and ruling out the first row ($B_0(D) = 6$). Hence
\begin{equation}\label{eq:comparison}
	E \text{ has a $1$-node predecessor}
	\quad \Longrightarrow \quad
	B_0(D) = 8 \ \text{ and } \ D = \ind{x = y} \text{ on } S
\end{equation}
for a unique pair of inputs $(x,y)$, at least one of which is used. The same implication holds with $D$ and $E$ interchanged.

\Needspace{8\baselineskip}
\subsubsection{The Predecessors of the Factors}

\begin{proofcases}[resume=analysis]
	\item\label{case:both-two}
	\emph{Some factor~$D$ has two $2$-nodes $A, B$ as predecessors.}

	We first eliminate two subconfigurations for \emph{any} such factor, enabling us to apply the remaining subcase symmetrically to both factors if needed.

	\begin{enumerate}[label=(\alph*),leftmargin=2em]
		\item\label{case:shared}
		\emph{$A$ or $B$ also feeds~$E$ directly.}
		Suppose $D = A \oplus B$ and $E = A \oplus L$ up to negations. Since $D^2=D$, we have
		\[
			DE = DE', \qquad E' = 1 \oplus D \oplus E.
		\]
		Since the two copies of~$A$ cancel, we can replace~$E$ just before~$M$ by a suitably negated $\mathrm{XOR}$ of~$B$ and~$L$. Here $B \ne L$, since otherwise $D$ and $E$ would agree up to negation, contrary to normalization. The diagram shows the case $D=A\oplus B$ and $E=A\oplus L$, so $E'=1\oplus B\oplus L$.

		The node~$A$ still feeds~$D$ and~$L$ feeds the new gate, so both $G(C)$ and $I(C)$ are unchanged. In the resulting minimal counterexample, $B$ is a $3$-node, contradicting \caseof{case:three}.

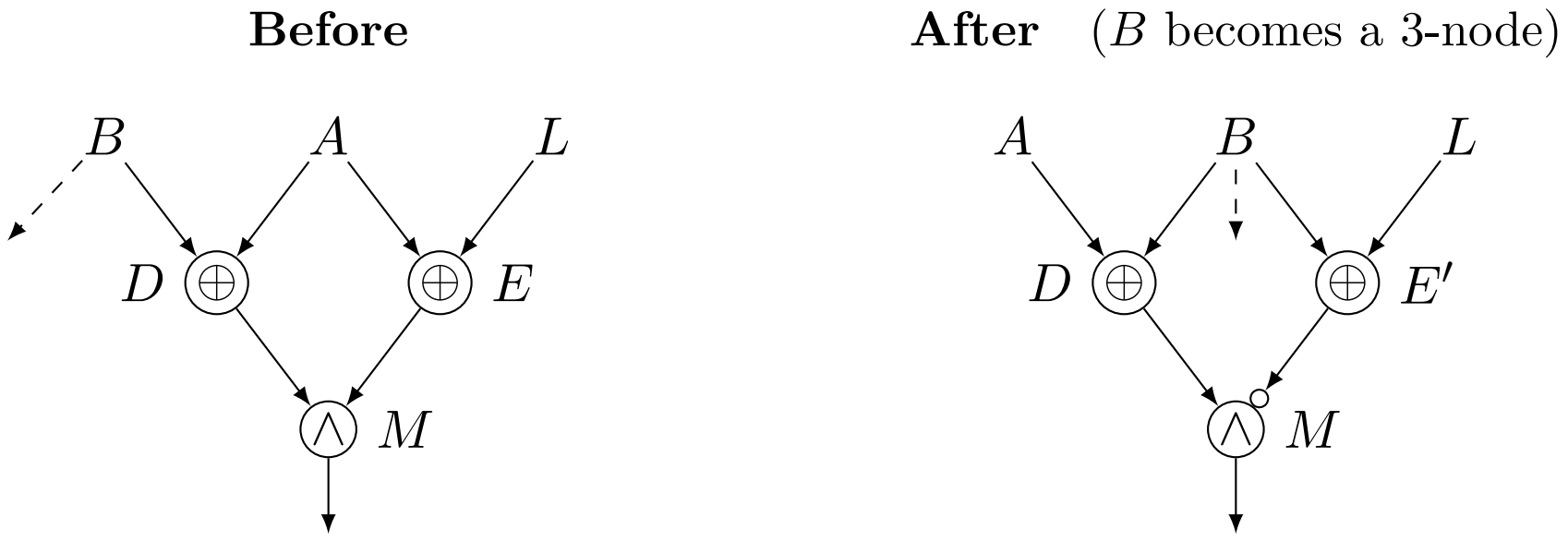
		\begin{center}
			\begin{tikzpicture}
				\begin{scope}
					\node[anchor=base,font=\small] at (1.6,2.75) {\textbf{Before}};
					\node[input] (B) at (0,2.1) {$B$};
					\node[input] (A) at (1.6,2.1) {$A$};
					\node[input] (L) at (3.2,2.1) {$L$};
					\node[gate,label=left:$D$] (D) at (.8,1.05) {$\oplus$};
					\node[gate,label=right:$E$] (E) at (2.4,1.05) {$\oplus$};
					\node[gate,label=right:$M$] (M) at (1.6,0) {$\land$};

					\foreach \s/\t in {B/D,A/D,A/E,L/E,D/M,E/M}
						\draw[wire] (\s) -- (\t);
					\draw[wire,dashed] (B) -- ++(-.7,-.75);
					\draw[wire] (M) -- ++(0,-.75);
				\end{scope}

				\begin{scope}[xshift=6.5cm]
					\node[anchor=base,font=\small] at (1.6,2.75) {\textbf{After}\quad ($B$ becomes a $3$-node)};
					\node[input] (A) at (0,2.1) {$A$};
					\node[input] (B) at (1.6,2.1) {$B$};
					\node[input] (L) at (3.2,2.1) {$L$};
					\node[gate,label=left:$D$] (D) at (.8,1.05) {$\oplus$};
					\node[gate,label=right:$E'$] (E) at (2.4,1.05) {$\oplus$};
					\node[gate,label=right:$M$] (M) at (1.6,0) {$\land$};

					\foreach \s/\t in {A/D,B/D,B/E,L/E,D/M}
						\draw[wire] (\s) -- (\t);
					\draw[negwire] (E) -- (M);
					\draw[wire,dashed] (B) -- ++(0,-.75);
					\draw[wire] (M) -- ++(0,-.75);
				\end{scope}
			\end{tikzpicture}
		\end{center}

		\item\label{case:both-inputs}
		\emph{Neither feeds~$E$ directly, and both $A, B$ are inputs.}
		Then $A$ and $B$ collide when~$D$ is fixed, so by \Cref{sec:eight} they cancel at $D = 0$ with $B_0(D) = 8$. Imposing $D = 0$ and fixing both $A, B$ via completion yields
		\[
			\underbrace{2}_{A, B}
			+ \underbrace{2}_{\text{their other wires}}
			+ \underbrace{3}_{D, E, M}
			+ \underbrace{1}_{\text{mark from } M} = 8.
		\]
		The two marks from $A, B$ do not enter~$E$ directly; before~$M$, they could pass through an $\mathrm{XOR}$ gate only by meeting there, which would require a second $\mathrm{XOR}$ gate on $A, B$, duplicating~$D$ up to negation in violation of normalization. Hence no deleted gate is double-counted.

		\item\label{case:gated}
		\emph{Neither feeds~$E$ directly, and at least one of $A, B$ is a gate.}
		Apply the second row of \Cref{lem:parity} to~$D$ with request $D = 0$ (both predecessors are $2$-nodes and~$D$ admits no path reversal). At $D = 1$, the single mark from~$D$ pays $R \le 1$; at $D = 0$, we have $R \le 2$, so the blocking argument of \Cref{sec:parity} would supply the missing second unit if $K(E) \setminus K(D)$ contained an input or a $2$-gate. Therefore,
		\begin{equation}\label{eq:inclusion}
			\text{every input and every $2$-gate in } K(E) \text{ belongs to } K(D).
		\end{equation}
		If both predecessors of~$E$ were also $2$-nodes, subcases~\ref{case:shared} and~\ref{case:both-inputs} would be ruled out for~$E$ as well, yielding the symmetric inclusion of all inputs and $2$-gates of~$K(D)$ in~$K(E)$. The topologically latest among the four predecessors of $D$ and $E$ could not reach any earlier predecessor and would therefore have to feed both $D$ and $E$ directly, contradicting subcase~\ref{case:shared}. Consequently, $E$ has a $1$-node predecessor~$J$, which must be a gate because a $1$-input feeding only~$E$ cannot lie in~$K(D)$.
	\end{enumerate}

	\noindent
	We finish subcase~\ref{case:gated}. By~\eqref{eq:comparison}, we have $B_0(D) = 8$ and $D = \ind{x = y}$ on~$S$ for a unique pair of inputs $(x, y)$, where we choose~$x$ to be used. Impose $D = 0$ directly and fix both $x, y$ by completion. The following nodes and mark account for six units.
	\[
		D, \quad \text{one predecessor of } D, \quad E, \quad J, \quad M, \quad \text{one mark from } M.
	\]
	Input~$x$ cannot feed~$D$ directly: otherwise the other predecessor of~$D$ would agree with~$y$ up to negation on~$S$ and hence would be~$y$ itself by normalization, placing us in subcase~\ref{case:both-inputs}. Eliminating~$x$ therefore contributes a seventh unit.

	Furthermore, $x$ must have an outgoing wire to a node other than $E$ and $J$: if $x$ feeds either~$E$ or~$J$, then~\eqref{eq:inclusion} places~$x$ in~$K(D)$, and no path to~$D$ can pass through the $1$-gates~$E$ or~$J$. Choose such a wire from~$x$. If it enters neither~$A$ nor~$B$, marking it yields the eighth unit (before~$M$ a single mark stops at the first $\mathrm{XOR}$ gate, and after~$M$ standard propagation applies).

	\smallskip
	\noindent
	\begin{minipage}[c]{.33\linewidth}
		
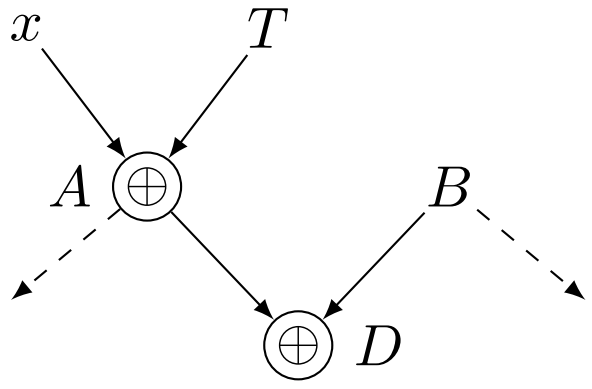
\centering
		\begin{tikzpicture}
			\node[input] (x) at (0,2.1) {$x$};
			\node[input] (T) at (1.6,2.1) {$T$};
			\node[input] (B) at (2.8,1.05) {$B$};
			\node[gate,label=left:$A$] (A) at (.8,1.05) {$\oplus$};
			\node[gate,label=right:$D$] (D) at (1.8,0) {$\oplus$};

			\foreach \s/\t in {x/A,T/A,A/D,B/D}
				\draw[wire] (\s) -- (\t);
			\foreach \s/\dx in {A/-.9,B/.9}
				\draw[wire,dashed] (\s) -- ++(\dx,-.75);
		\end{tikzpicture}
	\end{minipage}\hfill
	\begin{minipage}[c]{.64\linewidth}
		If instead the wire enters $A = x \oplus T$ up to negation (or symmetrically~$B$), we eliminate~$A$ by bypassing it \emph{instead of} identifying $A$ and $B$ first. Because both $x$ and $D$ are fixed, $T$ and $B$ now agree up to negation. Moreover, $T \ne B$ (otherwise $D$ would agree with~$x$ up to negation on~$S$). After discarding $D, E, J, M$ and removing~$A$, if either~$T$ or~$B$ loses all remaining uses it is discarded directly; otherwise, identifying $T$ and $B$ (retaining the earlier node) eliminates the later one. In every case, two nodes are saved in place of the single predecessor of~$D$ originally counted, supplying the eighth unit.
	\end{minipage}

	\henceforth{Each factor now has one $1$-node and one $2$-node as predecessors. By~\eqref{eq:comparison}, each tests the equality of a unique pair of inputs.}

	\item\label{case:pred-gate}
	\emph{At least one predecessor of a factor is a gate.}

	\begin{enumerate}[label=(\alph*),leftmargin=2em]
		\item \emph{Some such predecessor is a $1$-gate.}
		Replace this $1$-gate and the factor it feeds by a single $\mathrm{XOR}$ gate (with appropriate wire negation) directly comparing the two inputs tested by that factor. Since at least one of these two inputs is already used, we eliminate a gate while adding at most one used input, strictly decreasing $(\mu(C), G(C))$ lexicographically.

		\item \emph{All such predecessor gates are $2$-gates.}
		Let $A$ be such a $2$-gate feeding~$D$; the other predecessor of~$D$ is then a $1$-input~$x$. By \caseof{case:two}, $A$ either has a $1$-node predecessor or admits a path reversal. In the former case take the path $A \to D$; in the latter, extend the reversible path ending at~$A$ by the edge $A \to D$. Because the other incoming wire of~$D$ comes directly from the input~$x$, the resulting path to~$D$ is unique in both cases, showing that~$D$ admits a path reversal and contradicting \caseof{case:reverse}.

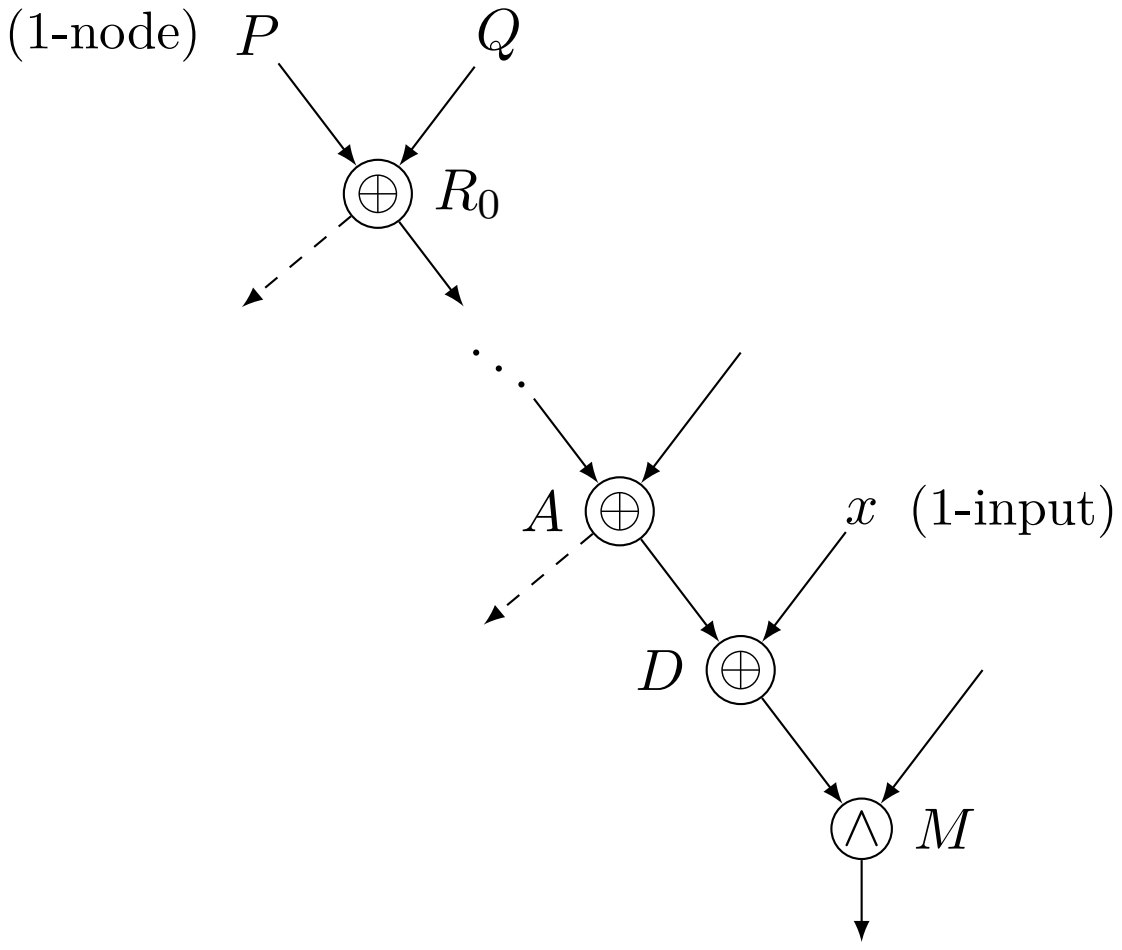
		\begin{center}
			\begin{tikzpicture}
				\node[input,label=left:{\small($1$-node)}] (P) at (0,5.25) {$P$};
				\node[input] (Q) at (1.6,5.25) {$Q$};
				\node[gate,label=right:$R_0$] (R0) at (.8,4.2) {$\oplus$};
				\node[input] (dots) at (1.6,3.15) {$\ddots$};
				\node[gate,label=left:$A$] (A) at (2.4,2.1) {$\oplus$};
				\node[input,label=right:{\small($1$-input)}] (x) at (4,2.1) {$x$};
				\node[gate,label=left:$D$] (D) at (3.2,1.05) {$\oplus$};
				\node[gate,label=right:$M$] (M) at (4,0) {$\land$};

				\foreach \s/\t in {P/R0,Q/R0,R0/dots,dots/A,A/D,x/D,D/M}
					\draw[wire] (\s) -- (\t);
				\foreach \s in {R0,A}
					\draw[wire,dashed] (\s) -- ++(-.9,-.75);
				\draw[wire] (3.2,3.15) -- (A);
				\draw[wire] (4.8,1.05) -- (M);
				\draw[wire] (M) -- ++(0,-.75);
			\end{tikzpicture}
		\end{center}
	\end{enumerate}

	\henceforth{Henceforth, each factor directly compares a $1$-input and a $2$-input. The two pairs must be distinct, since otherwise the factors would agree up to negation on~$S$.}
\end{proofcases}

\subsubsection{The Two Pairs of Inputs}

\begin{proofcases}[resume=analysis]
	\item\label{case:disjoint}
	\emph{The two pairs of inputs are disjoint.}

	Impose $D = 0$ and fix both inputs of~$D$ within the bound $B_0(D) = 8$. The $2$-input of~$D$ provides one external mark (which cannot enter~$E$ and stops at any $\mathrm{XOR}$ gate before~$M$), while the $1$-input of~$E$ loses its sole use when~$E$ is discarded. Together,
	\[
		\underbrace{2}_{\text{inputs of } D}
		+ \underbrace{1}_{\text{outside mark}}
		+ \underbrace{1}_{\text{$1$-input of } E}
		+ \underbrace{3}_{D, E, M}
		+ \underbrace{1}_{\text{mark from } M} = 8,
	\]
	which pays the cost and yields a contradiction.

	\item\label{case:common}
	\emph{The two pairs share exactly one input.}

	Write $M = \ind{x = y}\ind{y = z} = \ind{x = y = z}$. The shared input~$y$ is a $2$-input and $x, z$ are $1$-inputs, so all three inputs are used exclusively at $D$ and $E$.

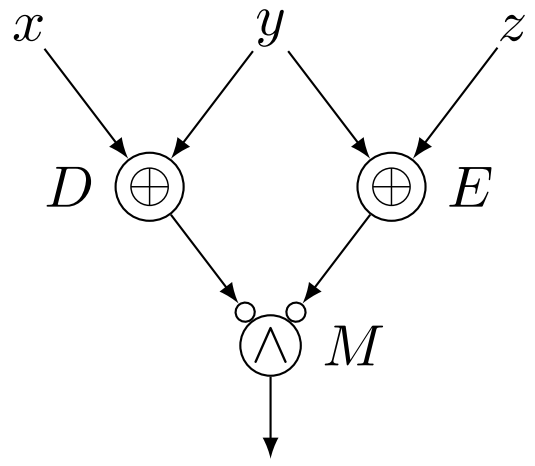
	\begin{center}
		\begin{tikzpicture}
			\node[input] (x) at (0,2.1) {$x$};
			\node[input] (y) at (1.6,2.1) {$y$};
			\node[input] (z) at (3.2,2.1) {$z$};
			\node[gate,label=left:$D$] (D) at (.8,1.05) {$\oplus$};
			\node[gate,label=right:$E$] (E) at (2.4,1.05) {$\oplus$};
			\node[gate,label=right:$M$] (M) at (1.6,0) {$\land$};

			\foreach \s/\t in {x/D,y/D,y/E,z/E}
				\draw[wire] (\s) -- (\t);
			\foreach \s in {D,E}
				\draw[negwire] (\s) -- (M);
			\draw[wire] (M) -- ++(0,-.75);

			\node[anchor=west,font=\small,text width=9cm] at (4.4,.75) {%
				On $T = S \cap \{x = y = z\}$, the three bits contribute $3y = 0$ in~$\F_3$
				and $M$ becomes constant~$1$. Restricting to~$T$ lowers the dimension by~$2$.
				The projection away from $(x,y,z)$ preserves dimension. The cost is
				$6\cdot 2-2\cdot 3=6$, matched by deleting $x,y,z$ and $D,E,M$.%
			};
		\end{tikzpicture}
	\end{center}

	Replacing $D, E$ by any two of the three equality tests $\ind{x = y}, \ind{y = z}, \ind{x = z}$ computes the same gate~$M$ with the same values of $\mu(C)$ and $G(C)$. Applying normalization and \Cref{sec:eight} to each such minimal counterexample shows that none of the three pairwise $\mathrm{XOR}$s $x \oplus y$, $y \oplus z$, $x \oplus z$ agrees with any input up to negation on~$S$, and each induces only its own collision.

	Consider the two parallel affine subspaces of~$S$
	\[
		T = S \cap \{x = y = z\}, \qquad T^* = S \cap \{1 - x = y = z\}.
	\]
	Both have codimension~$2$ in~$S$, because the linear parts of $x \oplus y$ and $y \oplus z$ are linearly independent (neither they nor their sum $x \oplus z$ is constant on~$S$). An affine bit becomes constant on~$T$ or~$T^*$ if and only if its linear part lies in the span of these two linear parts, whose three nonzero elements correspond precisely to the three pairwise comparisons among $x, y, z$. Hence no coordinate becomes constant on~$T$ or~$T^*$, and no collisions occur outside $\{x, y, z\}$.

	On both subspaces, $M$ is constant, so the circuit dispenses with all three inputs $x, y, z$ as well as the gates $D, E, M$. On~$T^*$, the three bits sum to $(1 - y) + y + y = 1 + y$. Retaining~$y$, replacing~$r$ by $r - 1$, and deleting $x, z$ yields an admissible restriction of cost $6 \cdot 2 - 2 \cdot 2 = 8 \le \mu(C) + 1$, so~$T^*$ contains an accepting point by \Cref{sec:rules}.

	On~$T$, the three bits sum to $3y = 0$ in~$\F_3$. As in \Cref{sec:eight}, projection away from $(x, y, z)$ preserves dimension. Otherwise a translation flipping solely $x, y, z$ would also preserve~$T^*$, and at its accepting point the circuit would continue to accept even though $1 + y$ changes modulo~$3$. Dropping $x, y, z$ on~$T$ therefore produces an admissible restriction losing~$2$ dimensions and~$3$ coordinates, whose cost is
	\[
		6 \cdot 2 - 2 \cdot 3 = 6.
	\]
	Eliminating the three inputs $x, y, z$ together with the three gates $D, E, M$ saves~$6$ units, yielding the final contradiction.
\end{proofcases}

\noindent
Cases~\ref{case:disjoint} and~\ref{case:common} exhaust all possibilities for two distinct pairs of inputs, completing the proof of \Cref{thm:main}.

\subsection{Tight Bound and Lean Formalization}\label{sec:lean}

We briefly outline how the full proof improves the lower bound from $3n-11$ to the exact value in \Cref{conj:main}. For $n\ge 4$, the induction uses a more general model in which the $\mathrm{XOR}$ gates with no $\AND$ ancestors are described by an invertible linear system over~$\F_2$. This generalizes the path reversal in \Cref{sec:reverse}. The strengthened induction gives $G(\MODnr)\ge 3n-6$ on the full cube and shows that equality requires invariance under complementing all inputs.

Complementing the inputs changes their sum from $w$ to $n-w$, so it maps the accepting residue~$r$ to $n-r$ modulo~$3$. Since all three residues occur, invariance is equivalent to
\[
	r \equiv n-r \pmod 3
	\qquad\Longleftrightarrow\qquad
	n+r \equiv 0 \pmod 3.
\]
For the other two residues the lower bound is therefore $3n-5$. The full proof treats $n=3$ separately.

Both the lower bound and the matching construction have been verified in Lean~4. The formal statement is given by \href{https://github.com/aristk/knuth-conjecture/blob/15e276bca4bc621e33803fa89518883dfa5bb4b4/KnuthConjecture/MainTheorem.lean\#L89}{\texttt{KnuthConjecture.knuth}}. The proof is available at \url{https://github.com/aristk/knuth-conjecture}.

\bibliographystyle{alpha}
\Urlmuskip=0mu plus 1mu\relax
\bibliography{references_short}
\end{document}